\documentclass[aps,pra,twoside,twocolumn,10pt]{revtex4-2}
\usepackage[colorlinks=true, citecolor=red, urlcolor=blue ]{hyperref}
\usepackage{times,epsfig,amssymb,amsfonts,amsmath,bm,subfigure,mathtools,amsthm,braket,soul,enumitem,color,physics,graphics,graphicx}
\usepackage[normalem]{ulem}
\usepackage{comment}
\usepackage{epstopdf}
\newtheorem{theorem}{Theorem}

\newtheorem{definition}{Definition}
\newtheorem{proposition}{Proposition}

\newlist{steps}{enumerate}{1}
\setlist[steps]{label=\textit{Step~\arabic*.}, ref=\arabic*, wide}

\newcounter{casegroup}
\newlist{caselist}{enumerate}{1}
\setlist[caselist]{
  label=\textit{Case~\arabic{casegroup}\alph*.},
  ref=\arabic{casegroup}\alph*,
  wide,
  before=\stepcounter{casegroup}
}
\newcounter{point}
\newcommand{\point}{\par\refstepcounter{point}\textit{Point~\thepoint.}\ \ignorespaces}

\usepackage{xcolor}

\usepackage{optidef}

\begin{document}


\title{
Clifford ergotropic gaps and capacity: Witnesses  of quantum errors and absolute stabilizerness}


\author{Mrinmoy Samanta\(^{1,2}\), Sudipta Mondal\(^{1,2}\), Tanoy Kanti Konar\(^3\), Aditi Sen(De)\(^{1,2}\)}

\affiliation{\(^1\)Harish-Chandra Research Institute, Chhatnag Road, Jhunsi, Allahabad - 211019, India\\
\(^2\) Homi Bhabha National Institute, Training School Complex, Anushakti Nagar, Mumbai 400 094, India\\
\(^3\) Instytut Fizyki Teoretycznej, Wydzia\l{} Fizyki, Astronomii i Informatyki Stosowanej, Uniwersytet Jagiello\'nski, \L{}ojasiewicza 11, PL-30-348 Krak\'ow, Poland }

\begin{abstract}
In realistic quantum architectures, the unitary operations that maximize the extractable work from a quantum system are often restricted to the underlying physical implementation. Clifford ergotropy (CE) addresses this restriction by limiting the allowed operations to global Clifford unitaries. We introduce the notion of $k$-local Clifford ergotropic gap (CEG) defined as the difference between the global and \(k\)-local Clifford ergotropies, and global Clifford ergotropic capacity (GCEC), which is defined as the ergotropy that remains after the Clifford anti-ergotropy is subtracted from the CE. For stabilizer states, we prove that the CEG reduces to the difference between the sum of the von-Neumann entropies of all $k$ marginals and that of the entire state. We derive the conditions under which CEG identifies the locations of one or two error qubits in a stabilizer code state, thereby connecting thermodynamics with error correction. We illustrate that the proposed prescription works for the \([[5,1,3]]\)  code. Importantly, this finding can be beneficial for quantum error correction -- combining CEG with syndrome measurements allows us to determine both the locations and types of errors affecting upto two qubits, which single-shot syndrome measurements alone cannot achieve. Moreover, for single-and two-qubit states, a larger GCEC certifies that a stabilizer state is not absolutely stabilizer and, when expressed in terms of correlation functions, can detect entangled states in specific classes of two-qubit states.

\end{abstract}
\maketitle

\section{introduction}

Ergotropy quantifies the maximum amount of extractable energy from quantum system via unitary operations, described by a given Hamiltonian, referred to as a ``quantum battery"~\cite{Alicki2013, Le2018, Ferraro2018, andolina2019, santos2019, srijon2020, Santos2020, Crescente2020, Rossini2020, Dou2022, Hu2022, Campaioli2024}. It plays a central role in the design of quantum batteries, where the primary goals are to maximize the extractable work and protect it against environmental degradation~\cite{Binder2015, Campaioli2017, Barra2019, Gherardini2020, Kamin2020, Carrega2020, Ghosh2021}. Apart from its applications in quantum batteries, it plays a significant role in bridging quantum thermodynamics with quantum information theory and many-body physics~\cite{Hovhannisyan2013, Perarnau-Llobet2015, Francica2017, Francica2020, Alimuddin2019, Rossini2019, Sen2021, Mitchison2021, Touil2022, Konar2024, Ahmadi2024, Grazi2024, Formicola2025, Mitra2025, samanta2026}. For example, it has been connected to quantum resources such as entanglement and coherence \cite{Alimuddin2019, Francica2020, samanta2026}, and has been shown to distinguish ergodic and many-body localized phases \cite{Formicola2025}. Along with these theoretical developments, ergotropy has also been experimentally measured in several physical platforms, including superconducting circuits~\cite{superconducting_battrey_1, superconducting_battrey_2, AI_quantum_battery}, quantum dots~\cite{wennigerexpqdots}, organic semiconductors \cite{Quach2022}, and nuclear magnetic resonance \cite{Joshi2022}.

In realistic settings, the set of implementable operations is often limited by the underlying physical platform or operational requirements. This motivates considering constrained optimization problems in which the extractable energy is maximized over a restricted class of operations.  For example, restricting to incoherent operations in the energy eigenbasis of the battery Hamiltonian leads to the concept of  incoherent ergotropy, and the remainder is the coherent ergotropy~\cite{Francica2020}. In continuous variable systems, one can naturally restrict only to the set of Gaussian operations. Towards building a quantum battery on circuits, one can, instead, restrict to the Clifford unitary operations, free operations in quantum computing. This restriction gives rise to the recently introduced notion of  ``Clifford ergotropy"(CE) thereby connecting quantum computing with quantum thermodynamics~\cite{maity2026}. However, its generalization to multiple parties and the study of its properties remain limited. Very recently, Kerzner et al.~\cite{kerzner2026} have reported how the CE of multiqubit systems can be computed efficiently, for example, for stabilizer Hamiltonians.

In this work, besides deriving a closed-form expression for Clifford ergotropy (CE) under global Clifford operations, we introduce the notion of \(k\)-local ergotropy, defined through local Clifford operations by partitioning an arbitrary $N$-party system into $k$ parts and allowing only local Clifford operations on each part. The corresponding \(k\)-local Clifford ergotropic gap (CEG) is the difference between the global and $k$-local Clifford ergotropies~\cite{Yang2023}. For stabilizer states, we prove that it can be expressed as the difference between the sum of the von-Neumann entropies of the \(k\)-parts and the von-Neumann entropy of a global state, which reduces to the mutual information for the two-party states. 

We demonstrate that CEG and, correspondingly, the global Clifford ergotropic capacity (GCEC), defined as the difference between CE and Clifford anti-ergotropy, have several applications in quantum information theory. {In particular, we find that when errors occur on either one or two qubits independently, CEG can identify the locations of errors, although it cannot determine the type of noise. This can be beneficial since conventional syndrome measurements such as \([[5,1,3]]\) code can uniquely identify single-qubit errors but cannot uniquely identify arbitrary two-qubit errors \cite{Gong2022,Laflamme1996}. Our results, therefore, demonstrate that combining syndrome measurements with the ergotropic gap enables the identification of both the locations and types of errors on up to two qubits. Further, we prove a state-independent upper bound on GCEC that every single- and two-qubit absolute stabilizer (ASTAB) states satisfy. Its violation guarantees that a state is not ASTAB, thereby serving as a witness of stabilizer states that are not ASTAB. Moreover, we find that GCEC, which can be written in terms of correlation functions, can act as a detector of entanglement for a class of two-qubit states. The same correlation matrix also determines the teleportation fidelity and the violation of Bell inequalities~\cite{HORODECKI199621,HORODECKI1995340}.

The paper is organized in the following manner. Sec. \ref{sec:ce_ms} provides a closed-form expression of global Clifford ergotropy, Clifford ergotropic gap and global Clifford ergotropic capacity. In Sec. \ref{sec:connectentropy}, we first present that CEG is connected with entropy and show that it can identify the errors on single- and two-qubit systems. The detection of non-ASTAB states in terms of GCEC is presented in Sec. \ref{sec:ergocapastab}. Sec. \ref{sec:GCECbipartite} shows that GCEC can also serve as a detector of entanglement for some classes of two-qubit states. The concluding remarks are included in Sec. \ref{sec:conclu}.

\section{Clifford ergotropy gap and capacity in multipartite systems}
\label{sec:ce_ms}

Let us first define the Clifford and  \(k\)-local Clifford ergotropies, which lead to the notion of \(k\)-local Clifford ergotropic gap and global Clifford ergotropic capacity. We also arrive at closed-form expressions for both quantities.

\subsection{$k$-Local Clifford ergotropic gap and global Clifford
ergotropy capacity: Definitions}
\label{sec:framework}

We consider a system of \(N\) qubits described by a given Hamiltonian \(H\), prepared in a state \(\rho_{_N}\). By varying the system parameters of \(H\), the system is driven through a unitary evolution \(U\). The energy extracted is the decrease of its average energy, \(\Tr(\rho_{_N}H)-\Tr(U\rho_{_N}U^{\dagger}H) =\Tr(\rho_{_N}H)- \Tr(\rho_{_N}U^{\dagger}HU) \). The ergotropy is the maximum of this extracted energy optimized over all unitaries, while the anti-ergotropy describes the opposite process -- it is the maximum energy that can be stored, obtained by maximizing  the average energy over all unitaries. In this work, instead of optimizing over all unitaries, we restrict it to  
Clifford unitaries~\cite{maity2026}. To make this precise, let us consider the  set of Pauli operators on $N$ qubits as 
\begin{eqnarray}
\mathcal{P}_N&=&\left\{
\sigma^{\xi_1}\otimes \sigma^{\xi_2}\otimes\cdots\otimes \sigma^{\xi_N}
\,\middle|\,
\xi_i\in\{0,1,2,3\}
\right\},
    \label{eq:pauli_set}
\end{eqnarray}
where the set contains all \(4^N\) Hermitian Pauli strings without signs, with \(\sigma^0={I}\) and \(\sigma^{1,2,3}=\sigma^{x,y,z}\). These strings form an orthogonal operator basis, \(\Tr(PQ)=2^N\delta_{PQ}\) \(\forall P,Q \in \mathcal{P}_N\). Moreover, the \(N\)-qubit Clifford group \(\mathcal{C}\) consists of the unitaries that map Pauli strings onto Pauli strings, \(U^{\dagger}PU\in \pm \mathcal{P}_N\) for every \(P\in \mathcal{P}_N\).

\begin{definition}[Global Clifford ergotropy and anti-ergotropy]
The global Clifford ergotropy of an \(N\)-qubit state \(\rho_{_N}\) with respect to a Hamiltonian \(H\) is defined as
    \begin{eqnarray}
        \mathcal W_{\mathcal C}^G(\rho_{_N},H)
&=& \Tr(\rho_{_N} H)
- \min_{U\in\mathcal{C}}
\Tr
\big(
\rho_{_N} U^\dagger H U
\big).
\label{eq:global_ergo}
    \end{eqnarray}
Replacing the minimum over Clifford unitaries with a maximum yields  the Clifford anti-ergotropy, i.e., 
    \begin{eqnarray}
        \mathcal W_{\mathcal C}^{\mathrm{anti},G}(\rho_{_N},H)
        = \Tr(\rho_{_N} H)
        - \max_{U\in\mathcal{C}}
        \Tr\big(\rho_{_N} U^\dagger H U\big).
        \label{eq:anti_global}
    \end{eqnarray}
\end{definition}
Note that the anti-ergotropy is never positive; its magnitude is the maximum amount of energy that Clifford operations can store in the system~\cite{Salvia2021}. The difference between the global Clifford ergotropy and anti-ergotropy is called the global Clifford ergotropic capacity (GCEC)~\cite{Yang2023}, 
\begin{eqnarray}
C_{\mathcal{C}}^{G}=\mathcal{W}_{\mathcal{C}}^G-\mathcal{W}_{\mathcal{C}}^{\text{anti},G},
\end{eqnarray}
which is  the width of the energy window that global Clifford operation can reach from \(\rho_{_N}\).

Instead of global operations, if one restricts to local Clifford operations on each party or on blocks consisting of $k$ parties (\(k<N\)), we can obtain local Clifford ergotropy. For example, let us divide the \(N\)-qubit system into \(k\) partitions (\((2\leq k\le N)\)), denoted by \(\{\mathcal{A}_1|\mathcal{A}_2|\ldots |\mathcal{A}_k\}\) such that each partition \(\mathcal{A}_i\) contains at least one qubit and the Clifford unitary operation are applied independently on each partition, denoted \(U_{\mathcal{A}_i}\in \mathcal{C}_{\mathcal{A}_i}\), where \(\mathcal{C}_{\mathcal{A}_i}\) is the Clifford group on the partition \(\mathcal{A}_i\). Hence, the allowed operations on the entire system read \(U_k=\bigotimes_{i=1}^kU_{\mathcal{A}_i}\), leading to the definition of \(k\)-local Clifford ergotropy.  Note that such unitaries cannot create entanglement between different partitions. 

\begin{definition}[\(k\)-local Clifford ergotropy] The \(k\)-local Clifford ergotropy of an \(N\)-qubit state, \(\rho_{_N}\) with Hamiltonian \(H\) is given by
\begin{eqnarray}
\mathcal{W}_{\mathcal{C}}^{k-\text{loc}} (\rho_{_N},H) &=& \Tr(\rho_{_N}H) - \min_{U_k} \Tr(\rho_{_N}U_k^\dagger H U_k),\nonumber\\
    \label{eq:k_local_def}
\end{eqnarray}
where the minimization runs over \(U_k=\bigotimes_{i=1}^kU_{\mathcal{A}_i}~\text{with}~U_{\mathcal{A}_i}\in \mathcal{C}_{\mathcal{A}_i}\).
\end{definition}
 Note that for \(k=N\), only single-qubit Clifford gates are allowed, while for \(k=2\) the Clifford unitaries act on two blocks that together contain all \(N\) qubits.  Comparing the \(k\)-local ergotropy with the global ergotropy, one can define the following gap.
\begin{definition}[\(k\)-local Clifford ergotropic gap] The Clifford ergotropic gap is the difference between the global and the \(k\)-local Clifford ergotropy,
\begin{eqnarray}
     \Delta^{k-\mathrm{loc}}_{\mathcal{C}}(\rho_{_N},H)&=&\mathcal W_{\mathcal C}^G(\rho_{_N},H)-\mathcal{W}_{\mathcal{C}}^{k-\text{loc}}(\rho_{_N},H),\nonumber\\&=& \min_{U_k} \Tr(\rho_{_N}U_k^\dagger H U_k)\nonumber \nonumber\\
     &&~~~~~~-\min_{U\in \mathcal{C}}\Tr\big( \rho_{_N}U^\dagger H U\big).\nonumber\\
    \label{eq:gap_k_ergotropy}
\end{eqnarray}
    \label{eq:ergo_gap}
\end{definition}
Although the definitions above hold for any Hamiltonian, we take here the Hamiltonian acting on \(N\) non-interacting qubits, i.e., 
\begin{eqnarray}
H^{\xi}=\sum_{i=1}^{N}\sigma_i^{\xi},
\qquad
\xi\in\{1,2,3\},
\label{eq:Hamiltonian}
\end{eqnarray}
where the Pauli operators \(\sigma_i^\xi\) act on the qubit \(i\).
Note that each term of \(H^{\xi}\) belongs to \(\mathcal{P}_N\), so under a Clifford unitary,  \(H^\xi\) turns into a sum of \(N\) signed Pauli strings. In the next subsection, we determine how the computation of these quantities can be simplified by reducing the set of operations on which optimizations are defined.

\subsection{Simplification of  \(k\)-local Clifford ergotropy gap, anti-ergotropy and capacity}
\label{sec:compact_form_ge_ke}

The definitions above require optimization over Clifford groups which 
are finite, although grow very quickly with \(N\). Specifically,  the \(N\)-qubit Clifford group has \(2^{N^2+2N}\prod_{j=1}^N(4^j-1)\) elements \cite{Koenig2014}. Hence, for the efficient computation of Clifford ergotropy, it is useful if one can reduce the number of elements in the set. For the Hamiltonian in Eq.~\eqref{eq:Hamiltonian}, the optimization reduces to a search over sets of Pauli strings. A Clifford unitary maps each term \(\sigma_i^{\xi}\) of \(H^{\xi}\) to a Pauli string up to a sign, i.e.,  \(U^\dagger\sigma_i^{\xi}U=f_iP_i\) with \(f_i=\pm1\), where the Pauli strings \(P_i\) satisfy two properties; (i) \([P_i, P_j]=0\) for \(i\neq j\) and (ii) \(P_i \neq \pm {I}\) because unitary does not change the spectrum of any operator. Therefore, we have the following set on which optimization can be carried out.

\begin{definition}[Admissible Pauli tuples] The set of ordered \(N\)-tuples of independent and mutually commuting Pauli strings is
\begin{equation}
\mathcal{M}_N =
\left\{
(P_1,\ldots,P_N):
\begin{array}{l}
P_i \in \mathcal{P}_N,\\[2pt]
[P_i,P_j]=0,\quad \forall i, j,\\[2pt]
\displaystyle
\prod_{i=1}^{N}P_i^{a_i}
\neq \pm \mathbb{I}^{\otimes N},
\quad
\forall \mathbf{a}\neq0
\end{array}
\right\},
\end{equation}
where \(\mathbf{a}=(a_1,a_2,\ldots, a_N)\in \{0,1\}^N\), is a binary vector that specifies a subset of the Pauli strings, where \(a_i=1\) (\(a_i=0\)) indicates the inclusion (exclusion) of \(P_i\) in the product.  We label its elements as \(g_{_N}^{(m)}=(P_1^{(m)},\ldots,P_N^{(m)}),~m=1,\ldots,|\mathcal{M}_N|\).
\label{def:tuples_pauli}
\end{definition}

Up to signs, each \(g_{_N}^{(m)}\) is an ordered set of generators of the stabilizer group of an \(N\)-qubit pure stabilizer state. In Appendix~\ref{app:prop1}, we show that Clifford unitaries map \((\sigma_1^{\xi},\ldots,\sigma_{N}^{\xi})\) exactly onto the elements of \(\mathcal{M}_{N}\), with arbitrary signs. This leads to the following closed forms of quantities defined above.

\begin{proposition}(Global Clifford ergotropy, anti-ergotropy, and capacity). For the Hamiltonian in Eq.~\eqref{eq:Hamiltonian} and any \(N\)-qubit state \(\rho_{_N}\),
\begin{eqnarray}
\mathcal{W}_{\mathcal{C}}^{G}(\rho_{_N},H^{\xi})&=&\sum_{i=1}^{N}\Tr\big(\rho_{_N}\sigma_i^{\xi}\big)+F_G(\rho_{_N}),
\label{eq:WG_closed}\\
\mathcal{W}_{\mathcal{C}}^{\mathrm{anti},G}(\rho_{_N},H^{\xi})&=&\sum_{i=1}^{N}\Tr\big(\rho_{_N}\sigma_i^{\xi}\big)-F_G(\rho_{_N}),
\label{eq:Wanti_closed}\\
\text{and} \,\, \, C_{\mathcal{C}}^{G}(\rho_{_N},H^{\xi})&=&2F_G(\rho_{_N}),
\label{eq:CG_closed}
\end{eqnarray}
where
\begin{eqnarray}
F_G(\rho_{_N})=\max_{g_{_N}^{(m)}\in\mathcal{M}_N}\ \sum_{i=1}^{N}\big|\Tr\big(\rho_{_N}P_i^{(m)}\big)\big|=\max_{g_{_N}^{(m)}\in\mathcal{M}_N} E^{(m)},\nonumber\\
\label{eq:FG}
\end{eqnarray}
    \label{pro:GCE_AE_C}
\end{proposition}
where, \(E^{(m)}=\sum_{i=1}^{N}\big|\Tr\big(\rho_{_N}P_i^{(m)}\big)\big|\). The proof is given in Appendix~\ref{app:prop1}. After completing this work, we became aware that a closely related result on ergotropy for general stabilizer Hamiltonians has recently been obtained in Ref.~\cite{kerzner2026}.

The sum in Eq.~\eqref{eq:FG} does not depend on the order of the strings, and any reordering of an admissible tuple is also allowed. Thus, each unordered set of \(N\) strings appears \(N!\) times in \(\mathcal{M}_N\). Therefore, it is enough to search over unordered tuples \cite{kerzner2026}, which are
\begin{eqnarray}
\frac{|\mathcal{M}_N|}{N!}&=&\frac{1}{N!}\prod_{k=0}^{N-1}(2^{2N-k}-2^k).
    \label{eq:unord_tuple}
\end{eqnarray}
Although this number still grows super-exponentially with $N$, it is smaller than the order of the Clifford group by a factor of  \(N!2^{(N^2+5N)/2}\). Moreover, \(F_G\) does not depend on \(\xi\), and  \(0\leq F_G(\rho_{_N})\leq N\), with the upper bound being reached exactly by pure stabilizer states.

We now turn to the \(k\)-local Clifford ergotropy. For a partition \(\mathcal{A}_1|\ldots|\mathcal{A}_k\) in which  \(\mathcal{A}_i\) contains \(N_i\) qubits, we write the Hamiltonian as 
\begin{eqnarray}
H^{\xi}&=&\sum_{i=1}^k H_{\mathcal{A}_i}\otimes I_{\bar{\mathcal{A}_i}}, \quad \text{with} \quad H_{\mathcal{A}_i}=\sum_{j\in \mathcal{A}_i}\sigma_j^{\xi},
    \label{eq:k_loc_ham}
\end{eqnarray}
where \(\bar{\mathcal{A}_i}\) denotes all qubits outside \(\mathcal{A}_i\). We also write \(g_{\mathcal{A}_i}^{(m)}=(P_{1,\mathcal{A}_i}^{(m)},\ldots,P_{N_i,\mathcal{A}_i}^{(m)})\) for the elements of \(\mathcal{M}_{N_i}\), the admissible tuples on the qubits of \(\mathcal{A}_i\).   

\begin{proposition}(\(k\)-local Clifford ergotropy). For the Hamiltonian in Eq.~\eqref{eq:Hamiltonian}, a partition \(\mathcal{A}_1|\ldots|\mathcal{A}_k\), and any \(N\)-qubit state \(\rho_{_N}\), we have 
\begin{eqnarray}
    \mathcal{W}_{\mathcal{C}}^{k-\mathrm{loc}}(\rho_{_N},H^{\xi})&=&\sum_{i=1}^k[\Tr(\rho_{\mathcal{A}_i}H_{\mathcal{A}_i})+F_{\mathcal{A}_i}(\rho_{\mathcal{A}_i})],\nonumber\\
    \label{eq:kloc_sim}
\end{eqnarray}
where \(\rho_{\mathcal{A}_i}=\Tr_{\bar{\mathcal{A}_i}}\rho_{_N}\) is the reduced state of \(\mathcal{A}_i\), and 
\begin{eqnarray}
F_{\mathcal{A}_i}(\rho_{\mathcal{A}_i})&=&\max_{g_{\mathcal{A}_i}^{(m)}\in\mathcal{M}_{N_i}}\sum_{j=1}^{N_i}|\Tr(\rho_{\mathcal{A}_i}P_{j,\mathcal{A}_i}^{(m)})|.
    \label{eq:FA_i}
\end{eqnarray}
    \label{pro:kloc_ergo}
\end{proposition}
The proof is in a similar direction as in Proposition 1 (see Appendix~\ref{app:kloc_ergo}). Local Clifford unitaries cannot couple different partitions, so the optimization splits into \(k\) independent problems, each of the global type of Proposition~\ref{pro:GCE_AE_C}.
For \(k=N\), every group is a single qubit and \(\mathcal{M}_1=\{\sigma^x,\sigma^y,\sigma^z\}\). In this case, \(F_{\mathcal{A}_i}\) is the absolute value of the largest  component of the Bloch vector \(r_\alpha^{(i)}=\Tr(\rho_{\mathcal{A}_i}\sigma^\alpha)\) at qubit \(i\) and  hence,
\begin{eqnarray}
\mathcal{W}_{\mathcal{C}}^{N-loc}&=&\Tr(\rho_{_N}H^\xi)+\sum_{i=1}^N\max_{\alpha=x,y,z}|r_{\alpha}^{(i)}|,
    \label{eq:N-local_sim}
\end{eqnarray}
which is the \(N\)-local Clifford ergotropy. It shows that evaluating the $k$-local quantities requires optimizing only over Clifford groups on blocks of at most $k$ qubits, so the cost depends on the block size and not on $N$. 

Since \(\sum_{i}\Tr(\rho_{\mathcal{A}_i}H_{\mathcal{A}_i})=\Tr(\rho_{_N}H^{\xi})\), the Clifford ergotropic gap in Eq.~\eqref{eq:gap_k_ergotropy} reduces to 
\begin{eqnarray}
\Delta_{\mathcal{C}}^{k-\mathrm{loc}}(\rho_{_N}, H^{\xi})&=&F_G(\rho_{_N})-\sum_{i=1}^k F_{\mathcal{A}_i}(\rho_{\mathcal{A}_i}), 
    \label{eq:kergo_simplification}
\end{eqnarray}
thereby reducing the complexity in the computation of the Clifford ergotropic gap.   

\section{Noisy qubit detection by Clifford ergotropic gap}
\label{sec:connectentropy}

Let us explore how  CE can be used as a tool for detecting errors in single or multiple qubits in stabilizer codes, which we refer to as noise localization. Error correction is one of the focus areas to build the most fault-tolerant quantum computer for performing quantum tasks in a scalable manner. There are several techniques like syndrome measurements which can perform all the steps in the error correction of a quantum code~\cite{gottesman2005,Roffe2019,terhal_rmp_2015,Preskill2018,Wagner2022}. In particular, we focus on the effect of Pauli noise on the stabilizer codes and show that  Pauli noise on the physical state space can be detected via CE. Before presenting the error detection protocol as in Fig.~\ref{fig:schm_pro}, we first prove how the \(k\)-Clifford ergotropic gap reduces to the rank of the stabilizer group of the stabilizer state. 

An \(N\)-qubit stabilizer state can be represented as
\begin{eqnarray}
    \rho_{_N}^{\mathcal{S}} = \frac{1}{2^N}\sum_{g\in \mathcal{S}} g =\frac{1}{2^N}\overset{r}{\underset{i=1}{\prod}}({I}_{_N} + s_i),
    \label{eq:stabilizer_state}
\end{eqnarray}
where \(s_i\) represents signed \(N\)-qubit Pauli strings with \([s_i,s_j]=0\) for \(i\ne j\) and \(r\) denotes the number of independent stabilizers, which generate the group \(\mathcal{S}\) (with \(-I\notin \mathcal{S}\)) that stabilizes \(\rho_{_N}^{\mathcal{S}}\); we call \(r\) the rank of the stabilizer group. Similarly, after making \(k\) partitions of \(\rho_{_N}^{\mathcal{S}}\), each of the partition \(\mathcal{A}_i\) can be expressed in a similar form as in Eq.~\eqref{eq:stabilizer_state} with stabilizer groups of different ranks, \(r_i\). Considering these constructions, the following theorem holds for \(k\)-local Clifford ergotropic gap:

\begin{theorem}
    For an \(N\)-qubit stabilizer code state \(\rho_{_N}^{\mathcal{S}}\), the \(k\)-local Clifford ergotropic gap under the Hamiltonian \(H^{\xi} = \sum_i \sigma_i^{\xi}\) (\(\xi \in \{1,2,3\}\))
    equals the difference between the rank of the stabilizer group of the global state  and the sum of the rank of stabilizer groups of its local states, i.e., 
    \begin{equation}
        \Delta_{\mathcal{C}}^{k\text{-loc}}(\rho^S_{_N} ,H^\xi) =r- \sum_{i=1}^k r_i, \,\,  (k =2, \ldots N).
        \label{eq:k-localErgG}
    \end{equation}
\end{theorem}

\begin{proof} 
The energy of the passive state under Clifford unitary in  Eq.~(\ref{eq:FG}) can be rewritten as
\begin{eqnarray}
    F_{G}(\rho_{_N}^{\mathcal{S}})
&=& \max_{(P^{(m)}_1,\ldots,P^{(m)}_N)\in \mathcal{M}_N }\frac{1}{2^N}\sum_{i=1}^{N}\left| \sum_{g\in \mathcal{S}} \Tr(g P^{(m)}_{i})\right|,\nonumber\\
\label{eq:second_global}
\end{eqnarray}
where \(g\in \mathcal{S}\). By using the Pauli expectation value for stabilizer states \cite{sun2025}, the optimization can be efficiently calculated as
\begin{equation}
    \frac{1}{2^{N}} \sum_{g \in \mathcal{S}} \Tr\left(g P_{i}^{(m)}\right) =
    \begin{cases}
        1, & P_{i}^{(m)} \in \mathcal{S}, \\
        -1 & -P_{i}^{(m)} \in \mathcal{S},\\
        0, & \pm P_{i}^{(m)} \notin \mathcal{S}.
    \end{cases}
    \label{eq:condition_pauli}
\end{equation}
  Since the Pauli strings in each element of \(\mathcal{M}_N\) are mutually independent and the stabilizer group has rank \(r\), therefore at most \(r\) of these strings can belong to \(\pm\mathcal{S}\).  Consequently, we obtain \(E^{(m)}=x\le r\) for every element,
\((P^{(m)}_1,\ldots,P^{(m)}_N)\in\mathcal{M}_N\), which implies  \( F_G(\rho_{_N}^{\mathcal{S}})\leq r\). 

Conversely, for any element
\((P_1^{(n)},\ldots,P_N^{(n)})\in\mathcal{M}_N\), we can write 
\begin{eqnarray}
 F_{G}(\rho_{_N}^{\mathcal{S}}) =\max_{(P^{(m)}_1,\ldots,P^{(m)}_N)\in \mathcal{M}_N } E^{(m)} \geq     E^{(n)},
\end{eqnarray}
where we choose a particular element \((P_{1}^{(n)}, \ldots, P_{N}^{(n)}) \in \mathcal{M}_N\) in which \(r\) of the \(N\) Pauli strings lie in \(\pm\mathcal{S}\). Since these \(r\) Pauli strings are independent and commute with each other, we obtain \(E^{(n)}=r\) which implies that 
\( F_G(\rho_{_N}^{\mathcal{S}})\geq r\).
Combining these two inequalities of \(F_G(\rho_N^S)\), we arrive at  \( F_G(\rho_{_N}^{\mathcal{S}}) = r\). Therefore, we can write the global ergotropy of the stabilizer code state as
\begin{eqnarray}
    \mathcal W_{\mathcal C}^G(\rho^S_{_N},H^{\xi}) = \Tr(\rho_{_N}^{\mathcal{S}} H^{\xi}) + r,
    \label{eq:global_stabi}
\end{eqnarray}
which follows from \textbf{Proposition 1}. Following the same formalism, the \(k\)-local Clifford ergotropy with reduced stabilizer groups of rank \(r_i\) can be expressed as
\begin{eqnarray}
\mathcal W_{\mathcal{C}}^{k-\rm{loc}}(\rho_{_N}^{\mathcal{S}},H^{\xi}) &=& \sum_{i=1}^k \big[ \Tr[\rho^S_{\mathcal{A}_i} H_{\mathcal{A}_i}] +r_i \big]\nonumber\\ &=& \Tr(\rho_{_N}^{\mathcal{S}} H^{\xi}) + \sum_{i=1}^k r_i,
     \label{eq:k_local_stabi}
\end{eqnarray}
where \(\rho^S_{\mathcal{A}_i}= \Tr_{\bar{\mathcal{A}_i}}(\rho_{_N}^{\mathcal{S}})\). Combining Eqs.~(\ref{eq:global_stabi}) and (\ref{eq:k_local_stabi}), we have the desired result for \(k\)-local ergotropic gap in Eq. (\ref{eq:k-localErgG}).
\end{proof} 

\textbf{Corollary 1.} \emph{The \(k\)-local ergotropic gap of the stabilizer state is the difference between the sum of the local von-Neumann entropies and the global entropy, represented as}
\begin{equation}
    \Delta_{\mathcal{C}}^{k-\rm{loc}}=\sum_{i=1}^k \mathbf{S}(\rho_{\mathcal{A}_i}^{S}) -\mathbf{S}(\rho_{_N}^{S}),
    \label{eq:rentropy_diff}
\end{equation}
where \(\mathbf{S}(\sigma) = - \Tr(\sigma \log_2 \sigma)\) is the von-Neumann entropy of \(\sigma\). 
\begin{proof}
Eq.~\eqref{eq:k-localErgG} can be expressed as 
\begin{eqnarray}
    \Delta_{\mathcal{C}}^{k-\text{loc}}&=&r-\sum_{i=1}^kr_i=\sum_{i=1}^k(N_i-r_i)-(N-r),\nonumber\\&=&\sum_{i=1}^{k}\mathbf{S}(\rho_{\mathcal{A}_i}^S)-\mathbf{S}(\rho_N^S)=D\big (\rho_N^S||\otimes_i \rho_{\mathcal{A}_i}^S\big ),\nonumber\\
\end{eqnarray}
where we use the fact that the entropy of the stabilizer state is given by \(\mathbf{S}(\rho_N^S)=N-r\)~\cite{Audenaert_2005,Gross_2013}. The above result also shows that \(k\)-local ergotropic gap is the relative entropy between the global and the local states. 
\end{proof}

\begin{figure*}[t]
    \centering
\includegraphics[width=0.9\textwidth]{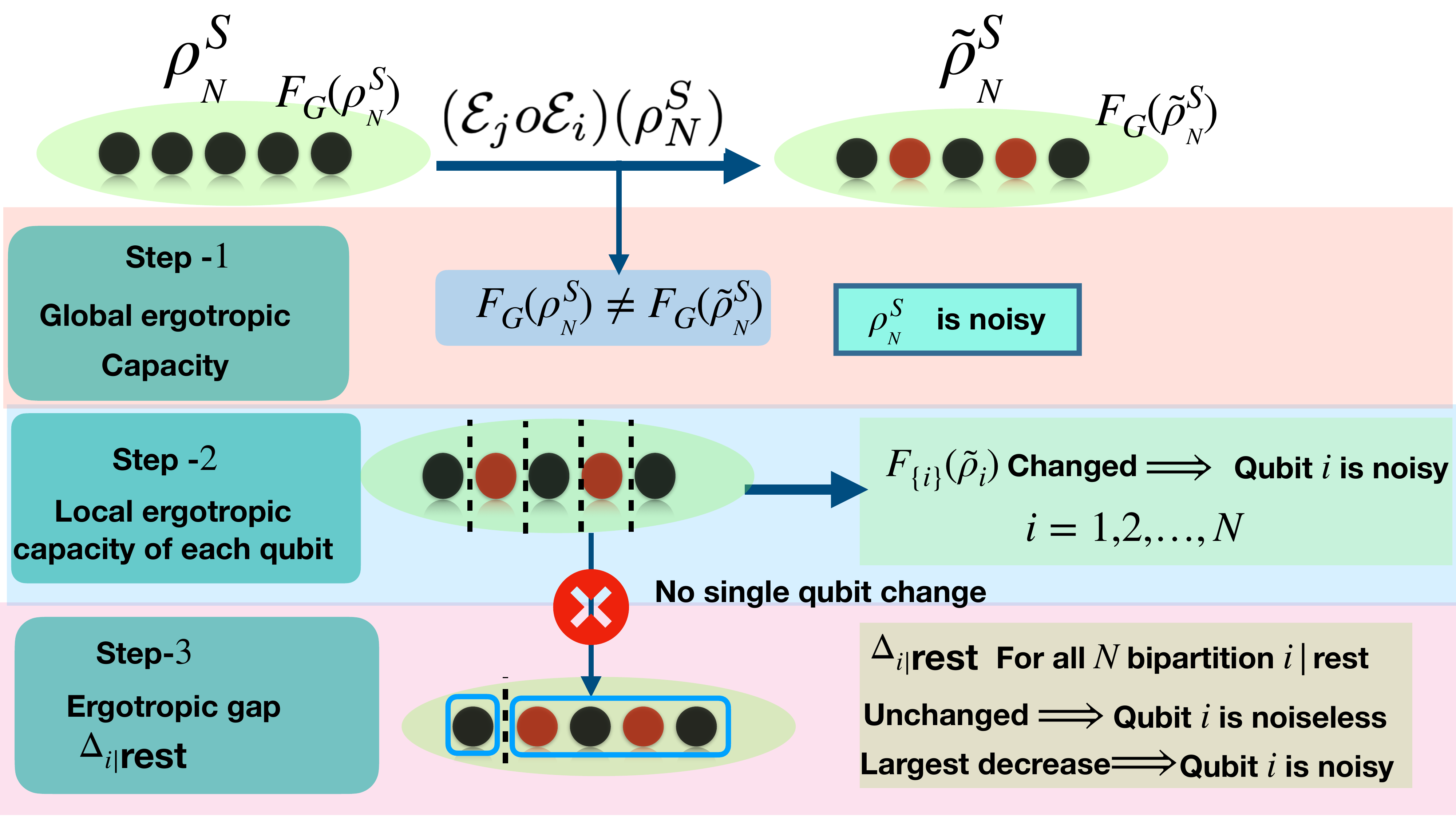}
    \caption{Schematic illustration of the detection and localization of single qubit  and two independent Pauli errors in an \(N\)-qubit stabilizer code state. First, the global quantity \(F_G\) is evaluated to detect the presence of noise. Next, the local quantity \(F_{\{i\}}\) is evaluated for each qubit to identify the noisy qubits. When the quantities \(F_{\{i\}}\) remain unchanged, the Clifford ergotropic gaps across all \(N\) bipartitions \(i|\mathrm{rest}\) are evaluated to locate the noisy qubits under the corresponding detection conditions. The red circles represent the qubits affected by noise.}
    \label{fig:schm_pro}
\end{figure*}

\subsection{Clifford ergotropy-based protocol to locate and detect errors}
\label{sec:protocol_error}

For a noiseless stabilizer code state, the CEG is given by the entropy difference in Eq.~\eqref{eq:rentropy_diff}. Noise affects the global and local Clifford ergotropies, and hence the CEG is modified due to noise. Here we use these changes to detect the noisy qubit in a given code.

Let us consider a stabilizer code state \(\rho_{_N}^{\mathcal{S}}\) with the stabilizer group \(\mathcal{S}\), and the noise acts independently on maximum two unknown qubits \(i\) and \(j\), as shown in Fig.~\ref{fig:schm_pro}. Due to the action of noise, the state changes as 
\begin{eqnarray}
\tilde{\rho}_{_N}^{\mathcal{S}} &=& (\mathcal{E}_j\circ\mathcal{E}_i)(\rho_{_N}^{\mathcal{S}}),
\nonumber\\
\mathcal{E}_i(\rho) &=& (1-p)\,\rho+p\,E_i\,\rho\,E_i,
\label{eq:n_state}
\end{eqnarray}
and similarly for \(\mathcal{E}_j\). Here, \( E_i\in\{X_i,Y_i,Z_i\}\) is a bit flip, a bit-phase flip, or a phase flip noise on qubit \(i\), which occurs with probability \(p\), where \(0<p<1\). The errors on the two qubits may be of different types. By Eq.~\eqref{eq:n_state}, the noisy state is a mixture of the error free code state, \(\rho_{_N}^{\mathcal{S}}\) and the states with an error on qubit \(i\), or  on qubit \(j\), or on both. We now present a protocol that first detects the noise and then locates the noisy qubits. It consists of three steps:

\begin{steps}
\item\label{protocol:detection} \textbf{Compute GCEC.} Using Eq.~\eqref{eq:CG_closed}, evaluate the global Clifford ergotropic capacity of the noisy state, $C_{\mathcal{C}}^{G}(\tilde{\rho}_{_N}^{\mathcal{S}},H^{\xi})=2F_G(\tilde{\rho}_{_N}^{\mathcal{S}})$, and compare it with its noiseless value $C_{\mathcal{C}}^{G}(\rho_{_N}^{\mathcal{S}},H^{\xi})=2r$. If they are equal, the state is unaffected by the noise. If $C_{\mathcal{C}}^{G}(\tilde{\rho}_{_N}^{\mathcal{S}},H^{\xi})<2r$, the state is noisy.

\textbf{Detection of the noisy qubits.} A change in Step~\ref{protocol:detection} tells us the noise that has acted on the state, but not where it has acted. The next task is to find the location of the error, which we do in the next two steps.

\item\label{protocol:single_check} \textbf{Compute the capacity of each qubit.} For every qubit \(i\), evaluate the Clifford ergotropic capacity (CEC) of its reduced state \(\tilde{\rho}_i\), $C_{\mathcal{C}}^{G}(\tilde{\rho}_i,\sigma_i^{\xi})=2F_{\{i\}}(\tilde{\rho}_i)
=2\max_{\alpha\in \{x,y,z\}}|\Tr(\tilde{\rho}_i\,\sigma^{\alpha})|$, and compare it with its noiseless value \(2r_i\), where \(r_i\in\{0,1\}\) is the rank of the stabilizer group of qubit \(i\). Noise on qubit \(j\) cannot change the reduced state of any other qubit, so a qubit whose capacity has changed is noisy.

\item\label{protocol:i_rest} \textbf{Compute CEG, \(\Delta_{i|\mathrm{rest}}\).} If no capacity change is detected in Step \ref{protocol:single_check}, evaluate the Clifford ergotropic gap \(\Delta_{i|\mathrm{rest}}\) of each of the \(N\) bipartitions \(i|\mathrm{rest}\), given by Eq.~\eqref{eq:kergo_simplification} with \(\mathcal{A}_1=\{i\}\), and compare it with its noiseless value in Eq.~\eqref{eq:k-localErgG}. Under the conditions derived below, for a single error only, the gap of the noisy qubit changes, while when errors occur on two qubits, we identify the noisy qubits by the two largest decreases in gap, provided \(p\neq \frac12\) (Sec.~\ref{subsec:CEG2noise}).

\end{steps}

Note that the following steps indicate the noisy qubit in a quantum code, but it is unable to identify which Pauli noises has been acted on the physical qubit. Hence, for a single qubit, the location of error  detection is less efficient than the syndrome measurement which is discussed  in Appendix~\ref{app:CEG1error}.


\subsection{Locating errors via CEG: two-qubit case}
\label{subsec:CEG2noise}

Consider an \(N\)-qubit stabilizer code state \(\rho_{N}^S = 2^{-N}\sum_{g\in \mathcal{S}}g\), where \(\mathcal{S}=\langle s_1,s_2,\ldots,s_r\rangle\) is a stabilizer group of rank \(r\) with the generators \(s_k\). Let two independent errors act on different unknown qubits \(i\) and \(j\), with the same probability \(p\). The errors \(E_i\in\{X_i,Y_i,Z_i\}\) and \(E_j\in\{X_j,Y_j,Z_j\}\) may be of different types. Therefore, the action of each noise is given by
\begin{eqnarray}
    \mathcal{E}_k (\rho) = (1-p) \rho + p E_k \rho E_k,\, ~~k\in\{i,j\}.
    \label{eq:each_error_channel}
\end{eqnarray}
After the action of both noises, the state reads as
\begin{eqnarray}
  \tilde{\rho}_N^{\mathcal{S}} =  (\mathcal{E}_j \circ \mathcal{E}_i) (\rho_N^S) 
    &=& (1-p)^2 \rho_N^S + p(1-p) E_i \rho_N^S E_i\nonumber\\
    &+& p(1-p) E_j \rho_N^S E_j + p^2 E_i E_j \rho_N^S E_j E_i.\nonumber\\
    \label{eq:state_two_indep}
\end{eqnarray}
Note that the noisy state contains four terms. The first term represents the event that neither qubit is affected, and it occurs with probability $(1-p)^2$, while in the second and third terms, only the $i$th  or the $j$th qubit gets affected, and each of these occurs with probability $p(1-p)$. The last term carries the signature when both qubits are disturbed with probability $p^2$. Substituting the stabilizer representation of \(\rho_N^S\), we obtain
\begin{eqnarray}
    \tilde{\rho}_N^{\mathcal{S}} &=& \frac{1}{2^N} \sum_{g\in \mathcal{S}}\big[ (1-p)^2 g + p(1-p) E_i g E_i \nonumber\\
    &+& p(1-p) E_j g E_j + p^2 E_i E_j g E_j E_i  \big].
    \label{eq:state_tilde_two}
\end{eqnarray}
Each element $g\in\mathcal{S}$ is a Pauli string, so it either commutes or anti-commutes with each of the error operators $E_i$ and $E_j$. Therefore, we divide $\mathcal{S}$ into four sets according to these commutation relations,
\begin{eqnarray}
    \mathcal{S}_{++} &=& \{g \in \mathcal{S} : [g,E_i]=[g,E_j]=0\},\nonumber\\
    \mathcal{S}_{+-}&=& \{g\in \mathcal{S}: [g,E_i]=\{g,E_j\}=0\},\nonumber\\
    \mathcal{S}_{-+} &=& \{g\in \mathcal{S} : \{g,E_i\}=[g,E_j]=0\},\nonumber\\
    \mathcal{S}_{--} &=&\{g\in \mathcal{S}: \{g,E_i\}=\{g,E_j\}=0\},
    \label{eq:four_set}
\end{eqnarray}
such that \(\mathcal{S}_{++} \cup \mathcal{S}_{+-}\cup \mathcal{S}_{-+} \cup  \mathcal{S}_{--}=\mathcal{S}\). The first sign in each subscript is for \(E_i\) and the second is for \(E_j\) and \(+(-)\) means that \(g\) commutes (anti-commutes) with the error. Since an error that anti-commutes with $g$ changes the sign of the coefficient of  $g$, consequently, we can write Eq.~(\ref{eq:state_tilde_two}) as
\begin{eqnarray}
    \tilde{\rho}_N^{\mathcal{S}} &=& \frac{1}{2^N}\big[ \sum_{g\in \mathcal{S}_{++}} g + (1-2p)\sum_{g\in \mathcal{S}_{+-}} g \nonumber\\
    &+& (1-2p) \sum_{g\in \mathcal{S}_{-+}} g + (1-2p)^2 \sum_{g\in \mathcal{S}_{--}} g \big].
    \label{eq:state_union}
\end{eqnarray}
Since every element of \(\mathcal{S}\) can be expressed as a product of its independent generators, the state in Eq.~(\ref{eq:state_union}) can be characterized by the commutation relations of the generators with \(E_i\) and \(E_j\). Based on these commutation relations, we classify the state in Eq.~(\ref{eq:state_union}) into the following cases.

\begin{caselist}
    \item \label{case:2a} {\it Both error operators commute.} If \(E_i\) and \(E_j\) commute with all generators \(s_k\) of \(\mathcal{S}\),  every element of \(\mathcal{S}\) commutes with both error operators. In this case, \(\mathcal{S}=\mathcal{S}_{++}\) and hence, \(\tilde{\rho}_N^{\mathcal{S}}= \rho_N^S\).

\item \label{case:2b}  {\it only one error operator commute.} If one operator, say, \(E_j\) commutes with every generator of \(\mathcal{S}\) but \(E_i\) anti-commutes with some generators of \(\mathcal{S}\),  \(\mathcal{S}_{+-}=\mathcal{S}_{--}=\Phi\)  where \(\Phi\) denotes null set, and Eq.~\eqref{eq:state_union} reduces to 
\begin{eqnarray}
\tilde{\rho}_{N}^S = \frac{1}{2^N}\big[ \sum_{g \in \mathcal{S}_{++}} g + (1-2p) \sum_{g\in \mathcal{S}_{-+}} g \big].
    \label{eq:red_case2b}
\end{eqnarray}
To find the rank of \(\mathcal{S}_{++}\), let \(s_1\) be a generator that anti-commutes with \(E_i\). We keep \(\bar{s}_1=s_1\) and replace every other generator \(s_k\) that anti-commutes with \(E_i\) by \(\bar{s}_k=s_1s_k\), which commutes with \(E_i\). The new generators generate the same group \(\mathcal{S}\), and only \(\bar{s}_1\) anti-commutes with \(E_i\), while the remaining \(r-1\) generators commute with both error operators. Hence, the rank of \(\mathcal{S}_{++}\) is \(r-1\). A similar expression comes if we exchange \(i\leftrightarrow j\).

\item \label{case:2c} {\it Both error operators anti-commute.} Let \(\mathcal{S}=\langle s_1,s_2,\ldots,s_r\rangle\) be generated by \(r\) independent generators, and suppose that both \(E_i\) and \(E_j\) anti-commute with all of them, i.e., \(\{s_k,E_i\}=\{s_k,E_j\}=0\) with \(k=1,2,\ldots,r\). As in Case~\ref{case:2b}, we take the generators \(\bar{s}_1=s_1\) and \(\bar{s}_k=s_1s_k\) \((k\ge 2)\), which generate the same group, \(\mathcal{S}\). Then, $\bar{s}_1$ anti-commutes with both error operators, while the remaining $r-1$ generators commute with both. Consequently, every element of $\mathcal{S}$ either commutes with both $E_i$ and $E_j$ or anti-commutes with both, so that $\mathcal{S}_{-,+}=\mathcal{S}_{+,-}=\Phi$, and the rank of \(\mathcal{S}_{++}\) is \(r-1\). Hence we get
\begin{eqnarray}
    \tilde{\rho}_{N}^S = \frac{1}{2^N}\big[ \sum_{g \in \mathcal{S}_{++}} g + (1-2p)^2 \sum_{g\in \mathcal{S}_{--}} g \big].
\label{eq:case3_two_err}
\end{eqnarray}

\item \label{case:2d} \textit{All four sets are non-empty.} In this case, the noisy state keeps the general form given in Eq.~(\ref{eq:state_union}). Moreover, we can always choose an equivalent generating set of \(\mathcal{S}=\langle s_1,s_2,\ldots,s_r\rangle\), without changing the stabilizer state, such that one generator anti-commutes with \(E_i\) alone and the other anti-commutes with \(E_j\) alone, while the remaining \(r-2\) commute with both error operators (see Appendix~\ref{app:reduce_gen} for details). Consequently, the rank of \(\mathcal{S}_{++}\) is \(r-2\). With these four cases, we now go through the steps of the protocol.
\end{caselist}

{\it Step \ref{protocol:detection}. \textbf{Compute GCEC}.} To check whether the state is noisy,  the global term \(F_{G}(\tilde{\rho}_{N}^{S})\) is computed. For an arbitrary collection \((P_1^{(m)},P_2^{(m)},\ldots,P_N^{(m)})\in \mathcal{M}_N\), a string \(P_k^{(m)}\) contributes to \(E^{(m)}\) only if \(\pm P_k^{(m)} \in \mathcal{S}\) by Eq.~(\ref{eq:condition_pauli}), and from Eq.~(\ref{eq:state_union}), the contribution of \(P_k^{(m)}\) is \(1\), or \(q\) or \(q^2\) with \(q=|1-2p|\), depending on the set (in Eq.~(\ref{eq:four_set})) in which it lies. Let \(x^{(m)}_{++},x^{(m)}_{+-}, x^{(m)}_{-+},x^{(m)}_{--}\) be the number of strings in this collection of Pauli strings \(P_i^{(m)}\) that lie (up to a sign) in the four sets \(\mathcal{S}_{++},\mathcal{S}_{+-},\mathcal{S}_{-+}\) and \(\mathcal{S}_{--}\) respectively, such that \(x^{(m)}_{++}+x^{(m)}_{+-}+ x^{(m)}_{-+}+x^{(m)}_{--}\le r\), since the stabilizer group \(\mathcal{S}\) contains \(r\) the number of independent elements, because  the rank of \(\mathcal{S}\) is \(r\). Therefore, for the two independent  errors that occurred in qubits, we get
\begin{eqnarray}
    E^{(m)} = x^{(m)}_{++} + q (x^{(m)}_{+-} + x^{(m)}_{-+}) + q^2 x^{(m)}_{--}.
    \label{eq:two_noise_E_m}
\end{eqnarray}

For Case~\ref{case:2a}, since the noise does not change the original stabilizer state, the global term remains unchanged, i.e., \(F_G(\tilde{\rho}_N^{\mathcal{S}})=F_G(\rho_N^S)=r\). In Case~\ref{case:2b}, where \(\mathcal{S}_{+-}=\mathcal{S}_{--}=\Phi\), Eq.~\eqref{eq:two_noise_E_m} reduces to \( E^{(m)} = x^{(m)}_{++} + q x^{(m)}_{-+}\) with \(x_{++}^{(m)}\le r-1\), because \(\mathrm{rank}(\mathrm{S}_{++})=r-1\), and \(x_{++}^{(m)}+x_{-+}^{(m)}\le r\). Using these conditions, we obtain
\begin{eqnarray}
E^{(m)}&\le&x_{++}^{(m)}+q(r-x_{++}^{(m)}),\nonumber\\&=&rq+(1-q)x_{++}^{(m)},\nonumber\\&\le&rq+(1-q)(r-1),\nonumber\\&=&r-1+q.
    \label{eq:em_case_2b}
\end{eqnarray}
{To reach this bound, we note that the generators \(\bar{s}_k\) are independent and commute with each other, so there is always a Clifford operation under which \(P_k^{(m)}\to \bar{s}_k\) for \(k=1,2,\ldots,r\) and for this transformation, \(E^{(m)}=r-1+q\).}
Therefore, \(F_G(\tilde{\rho}_N^{\mathcal{S}})=r-1+q\). Next, we consider, Case~\ref{case:2c}, where $\mathcal{S}_{-+}=\mathcal{S}_{+-}=\Phi$. In this case, Eq.~(\ref{eq:two_noise_E_m}) reduces to \(E^{(m)}=x_{++}^{(m)}+ q^2 x_{--}^{(m)}\) with \(x_{++}^{(m)}\le r-1\) because \(\mathrm{rank}(\mathcal{S}_{++})=r-1\) and \(x_{++}^{(m)} + x_{--}^{(m)}\le r\). These are the condition of Case~\ref{case:2b} with \(q\) replaced by \(q^2\), so Eq.~\eqref{eq:em_case_2b} becomes \(E^{(m)}\le r-1+q^2\).
Unlike the previous cases, in Case~\ref{case:2d}, all four sets in Eq.~\eqref{eq:four_set} are non-empty, and hence all the terms in Eq.~(\ref{eq:two_noise_E_m}) contribute to \(E^{(m)}\). In this case, since \(\mathrm{rank}(\mathcal{S}_{++})=r-2\), and hence \(x_{++}^{(m)}\le r-2\). Using this together with \(q^2\le q\) for \(0\le q\le1\), we can bound Eq.~(\ref{eq:two_noise_E_m}) from above as 
\begin{eqnarray}
    E^{(m)} &\le& x_{++}^{(m)} + q\big( x_{+-}^{(m)} + x_{-+}^{(m)} + x_{--}^{(m)}\big),\nonumber\\
    &\le&x_{++}^{(m)} + q(r-x_{++}^{(m)}),\nonumber\\
    &\le & r-2 +2 q.
\end{eqnarray}
{ Under the similar Clifford transformation \(P_k^{(m)}\to \bar s_k\), the \(r-2\) generators contributes \(1\) and other two generators contributes \(q\), so this bound is attained. }
Therefore, in this case, \(F_G(\tilde{\rho}_N^{\mathcal{S}}) = r-2 +2q\). Combining the results obtained for all four cases, the global term of the noisy stabilizer state can be expressed as
\begin{eqnarray}
    F_G(\tilde{\rho}_N^{\mathcal{S}}) = \begin{cases}
        r \quad\quad\quad\quad~\quad~\quad \quad~\text{case}~\ref{case:2a}, \\
        r-1 + |1-2p| \quad ~~\text{case}~\ref{case:2b},\\
        r-1+(1-2p)^2 \quad \text{case}~\ref{case:2c},\\
        r-2 + 2 |1-2p| \quad ~\text{case}~\ref{case:2d}.
    \end{cases}
    \label{eq:in_short_form}
\end{eqnarray}
Using Eq.~\eqref{eq:CG_closed}, the GCEC decreases by 
\begin{eqnarray}
2r-2F_G(\tilde{\rho}_N^{\mathcal{S}})&=&0,\quad 2(1-q),\quad 2(1-q^2), \quad 4(1-q),\nonumber\\
    \label{eq:gcec_decrease_two_error}
\end{eqnarray}
in Cases \ref{case:2a}, \ref{case:2b}, \ref{case:2c} and \ref{case:2d}, respectively. For \(0<p<1\) we have \(q<1\), so the GCEC stays at \(2r\) only in Case~\ref{case:2a}, where the noise does not change the state. In all other cases, it decreases and Step \ref{protocol:detection} detects the noise. In Case~\ref{case:2d}, the decrease is exactly twice that of a single error in case~\ref{case:2b}. However, this step does not tell us which qubits are noisy.

{\it Step \ref{protocol:single_check}. \textbf{Compute the capacity of each qubit}.} We now calculate the capacity of every qubit \(k=1,2,\ldots,N\) from its reduced state \(\tilde{\rho}_k\). Let \(r_k\) be the rank of its stabilizer group \(\mathcal{S}_{\{k\}}\) before the noise. If \(r_k=0\), qubit \(k\) is maximally mixed, and its capacity vanishes with and without the noise. If \(r_k=1\),  \(\mathcal{S}_{\{k\}}=\{I,\pm\sigma^\alpha\}\) with \(\alpha\in\{x,y,z\}\). Since the two errors act on different qubits, at most one of them acts on qubit \(k\). If this error anti-commute with \(\sigma^\alpha\), then the state of the qubit \(k\) after the noise is given by
\begin{eqnarray}
    \tilde{\rho}_k=\frac{1}{2}[I\pm (1-2p)\sigma^\alpha],
\end{eqnarray}
and otherwise, it does not change. Therefore, the Clifford ergotropic capacity (CEC) is given by
\begin{eqnarray}
C_{\mathcal{C}}^{G}(\tilde{\rho}_k,\sigma_k^\xi)&=&\begin{cases}
    2r_k,\qquad \tilde{\rho}_k=\rho_k,\\ 2q,\qquad~ \tilde{\rho}_k\neq\rho_k.
\end{cases}
    \label{eq:two_cases}
\end{eqnarray}
If the CEC of a qubit changes, it is noisy and located in this step. The CEC of a noisy qubit does not change when the following condition holds:
\point\label{pt:first} Every element of the single-qubit stabilizer group \(\mathcal{S}_{\{k\}}\) of the noisy qubit \(k\in\{i,j\}\) commutes with the error \(E_k\).

If Point~\ref{pt:first} holds for both noisy qubits, no capacity changes, although Step~\ref{protocol:detection} shows that the state is noisy, and we go to Step~\ref{protocol:i_rest}.

{\it Step \ref{protocol:i_rest}. \textbf{Compute CEG, \(\Delta_{i|\mathrm{rest}}\)}.} If none of the capacities in Eq.~\eqref{eq:two_cases} changes, the noisy qubits have to be located in the gaps. We start with the bipartition \(i|\mathrm{rest}\) by setting \(\mathcal{A}_1=\{i\}\), in which the noisy qubit \(i\) is separated from all the other qubits,  denoted by the partition \(\bar{\mathcal{A}}_1=\{\mathrm{rest}\}\). By Eq.~\eqref{eq:kergo_simplification}, its gap is 
\begin{eqnarray}
\Delta_{i|\mathrm{rest}}(\tilde{\rho}_{N}^S)&=& F_G(\tilde{\rho}_{N}^S)- F_{\mathcal{A}_1}(\tilde{\rho}_{\mathcal{A}_1})-F_{\bar{\mathcal{A}}_1}(\tilde{\rho}_{\bar{\mathcal{A}}_1}).
    \label{eq:i_rest_gap}
\end{eqnarray}
Without noise, the gap is \(r-r_i-r_{\bar{i}}\) by Eq.~\eqref{eq:k-localErgG}, where \(r_{\bar{i}}\) is the rank of the stabilizer group \(\mathcal{S}_{\bar{\mathcal{A}}_1}\) of the rest. We now calculate all three terms for Case~\ref{case:2d}, where all four sets in Eq.~\eqref{eq:four_set} are non-empty. The first term is \(F_G(\tilde{\rho}_N^{\mathcal{S}})=r-2(1-q)\) by Eq.~\eqref{eq:in_short_form}. The second term remains \(F_{\mathcal{A}_1}(\tilde{\rho}_{\mathcal{A}_1})=r_i\), because the capacity of qubit \(i\) has not changed. For the third term, we trace out qubit \(i\) in Eq.~\eqref{eq:state_union}. Since the Pauli operators are traceless, only the elements of the form \(I_{\mathcal{A}_1}\otimes g_{\bar{\mathcal{A}}_1}\) survive, and all of them commute with \(E_i\). The rest is therefore affected only by the other error, \(E_j\). This error changes the state of the rest when the following condition holds for \(E_j\):
\point\label{pt:second}The stabilizer group \(\mathcal{S}_{\bar{\mathcal{A}}_1}\) of the rest, with \(\mathcal{A}_1=\{i\}\), contains an element that anti-commutes with the other error \(E_j\).

For the error \(E_i\), the condition is the same with \(i\leftrightarrow j\). If Point~\ref{pt:second} holds for \(E_j\), the state of the rest belongs to Case~\ref{case:2b} with \(\mathcal{S}\) replaced by \(\mathcal{S}_{\bar{\mathcal{A}}_1}\), and Eq.~\eqref{eq:in_short_form} gives 
\begin{eqnarray}
F_{\bar{\mathcal{A}}_1}(\tilde{\rho}_{\bar{\mathcal{A}}_1})=r_{\bar{i}}-1+q.
    \label{eq:fibar}
\end{eqnarray}
Inserting the three terms into Eq.~\eqref{eq:i_rest_gap}, we obtain
\begin{eqnarray}
\Delta_{i|\mathrm{rest}}(\tilde{\rho}_N^{\mathcal{S}})&=&r-2(1-q)-r_i-(r_{\bar{i}}-1+q),\nonumber\\&=&\Delta_{i|\mathrm{rest}}(\rho_N^S)-(1-q).
    \label{eq:i_rest_sim}
\end{eqnarray}
Thus, the gap of \(i|\mathrm{rest}\) decreases by \(1-q\). If Point~\ref{pt:second} does not hold for \(E_j\), the rest belongs to Case~\ref{case:2a}, so the third term keeps its noiseless value \(r_{\bar{i}}\), and the decrease is even larger, \(2(1-q)\). The result for \(j|\mathrm{rest}\) follows by exchanging \(i\) and \(j\). Hence, the gaps of both noisy qubits always decrease.

Let us now see when \(k\notin \{i,j\}\), on which no error acts. For \(k|\mathrm{rest}\) with \(\mathcal{A}_1=\{k\}\), the second term of Eq.~(\ref{eq:i_rest_gap}) is again \(r_k\), but the rest \(\bar{\mathcal{A}}_1\) now contains both noisy qubits. Its state has the same form as Eq.~\eqref{eq:state_union}, with \(\mathcal{S}\) replaced by the stabilizer group \(\mathcal{S}_{\bar{\mathcal{A}}_1}\) of the rest, whose rank is \(r_{\bar{k}}\), and Eq.~\eqref{eq:in_short_form} gives
\begin{eqnarray}
    F_{\bar{\mathcal{A}}_1}(\tilde{\rho}_{\bar{\mathcal{A}}_1})=\begin{cases}
        r_{\bar{k}} \qquad\qquad \quad~ \text{case}~\ref{case:2a},\\
        r_{\bar{k}} - 1 +q \qquad \text{case}~\ref{case:2b},\\
        r_{\bar{k}} -1 +q^2 \quad~~ \text{case}~\ref{case:2c},\\
        r_{\bar{k}} -2 +2 q \quad ~~\text{case}~\ref{case:2d}
    \end{cases}
    \label{eq:reduce_state_F_case}
\end{eqnarray}
where the cases refer to \(\mathcal{S}_{\bar{\mathcal{A}}_1}\). The gap of \(k|\mathrm{rest}\) decreases by 
\begin{eqnarray}
2(1-q),\quad 1-q, \quad (1-q)^2, \quad 0,
    \label{eq:dec_all}
\end{eqnarray}
for Cases~\ref{case:2a}, \ref{case:2b}, \ref{case:2c} and \ref{case:2d}, respectively. Since \(q<1\), it stays the same only in Case~\ref{case:2d}, which is the following condition:
\point\label{pt:third} For every qubit \(k\notin \{i,j\}\), the stabilizer group \(\mathcal{S}_{\bar{\mathcal{A}}_1}\) of the rest, with \(\mathcal{A}_1=\{k\}\), contains an element that anti-commutes with \(E_i\) but commutes with \(E_j\), and an element that commutes with \(E_i\) but anti-commutes with \(E_j\).

Using these conditions, we obtain the following theorem. 
\begin{theorem}
    Let two independent Pauli errors \(E_i\) and \(E_j\) with probability \(0<p<1\) act on two unknown qubits \(i\neq j\) of the stabilizer code state \(\rho_N^S\) such that the noisy state has the form of Eq.~(\ref{eq:state_union}) with all four sets non-empty (Case~\ref{case:2d}). We then pursue the following three steps of the protocol:
    \begin{itemize}
    \item[(i)] {\it Step~\ref{protocol:detection}:} The GCEC decreases from \(2r\) to \(2r-8p\) for \(p\le\frac{1}{2}\) and \(2r\) to \(2r-8(1-p)\) for \(p>\frac{1}{2}\), so the noise is detected. 

    \item[(ii)] {\it Step~\ref{protocol:single_check}:} The capacity of a noisy qubit changes if and only if Point~\ref{pt:first} does not hold for it, and the capacity of every other qubit is unchanged.

    \item[(iii)] {\it Step~\ref{protocol:i_rest}: If Point~\ref{pt:first} hold for both noisy qubits.}  The gap of \(i|\mathrm{rest}\) decreases by \(2p\) for \(0< p\le \frac{1}{2}\) [by \(2(1-p)\) for \(1/2<p< 1\)] if Point~\ref{pt:second} holds for the error \(E_j\), i.e.,  \(\mathcal{S}_{\mathcal{A}_{\bar{i}}}\)
        contains an element that anti-commutes with \(E_j\). The same holds for \(j|\mathrm{rest}\) with \(i\leftrightarrow j\). For \(k\notin \{i,j\}\), the gap of \(k|\mathrm{rest}\) is unchanged if Point~\ref{pt:third} holds for this \(k\).
    \end{itemize}
   Consequently, if Point~\ref{pt:first} and Point~\ref{pt:second} hold for both errors and Point~\ref{pt:third} holds for every \(k\notin\{i,j\}\), the two noisy qubits are located exactly in Step~\ref{protocol:i_rest}, i.e., by the gaps of \(i|\mathrm{rest}\) and \(j|\mathrm{rest}\) change and all other gaps remain unchanged.
   \label{the:two_ind_noise}
\end{theorem}

\begin{proof}
\((i)\) By Eq.~(\ref{eq:gcec_decrease_two_error}), the GCEC decreases by \(4(1-q)\), where \(1-q=2p\) for \(p\le\frac{1}{2}\) and \(2(1-p)\) for \(p>\frac{1}{2}\). \((ii)\) By Eq.~(\ref{eq:two_cases}), a capacity changes if and only if the error on that qubit does not satisfy Point~\ref{pt:first}. \((iii)\) If Point~\ref{pt:second} holds for \(E_j\), the gap of \(i|\text{rest}\) decreases by \(1-q\) by Eq.~(\ref{eq:i_rest_sim}). If Point~\ref{pt:third} holds for \(k\notin\{i,j\}\), both \(F_G(\tilde{\rho}_N^{\mathcal{S}})\) and \(F_{\bar{\mathcal{A}}_1}\) decrease by \(2(1-q)\), so the gap of \(k|\text{rest}\) is unchanged.
\end{proof}

\textbf{Example: \([[5,1,3]]\) stabilizer code state.} The stabilizer group of the \([[5,1,3]]\) code state is \(\mathcal{S}=\langle XZZXI, IXZZX, XIXZZ, ZXIXZ\rangle\) \cite{Bao2022}. It has rank $r=4$, so it contains $2^r=16$ elements. As an example, let \(E_1=X_1\) and \(E_2=X_2\) act on the first two qubits, \(i=1\) and \(j=2\). Depending on the commutation relation of the element with both  errors, the four possible states are given by
\begin{eqnarray}
    \mathcal{S}_{++} &=& \{IIIII, IXZZX, XIXZZ,XXYIY\},\nonumber\\
    \mathcal{S}_{+-}&=& \{XZZXI,XYIYX, IZYYZ, IYXXY\},\nonumber\\
    \mathcal{S}_{-+} &=& \{ZXIXZ, ZIZYY, YXXYI, YIYXX \},\nonumber\\
    \mathcal{S}_{--} &=& \{ YYZIZ, YZIZY, ZYYZI, ZZXIX\}.
\end{eqnarray}
All four sets are non-empty, so the errors belong to Case~\ref{case:2d}. 

{\it Step~\ref{protocol:detection}.} By Eq.~(\ref{eq:in_short_form}), \(F_{G}(\tilde{\rho}_N^{\mathcal{S}})=4-4p\) for \(0\le p\le\frac12\). The GCEC decreases from \(8\) to \(8-8p\), and the state is noisy.

{\it Step~\ref{protocol:single_check}.} The reduced state for each single qubit is \(\rho_{\{i\}}=\frac{1}{2}I_2\), both before and after noise. All the capacities are zero and none of them changes. Hence Point~\ref{pt:first} holds for both noisy qubits, and we go to Step~\ref{protocol:i_rest}.

{\it Step~\ref{protocol:i_rest}.} We have \(F_{\mathcal{A}_1}=0\) in every bipartition. The reduced states of the rest are given by (with \(q=1-2p\) for \(0\le p\le \frac{1}{2}\)),
\begin{eqnarray}
    \tilde{\rho}_{2345} &=& \frac{1}{16}\bigg[ IIII + XZZX + q \big(ZYYZ + YXXY \big)\bigg],\nonumber\\
    \tilde{\rho}_{1345} &=& \frac{1}{16}\bigg[ IIII + XXZZ + q\big( ZZYY + YYXX \big)\bigg],\nonumber\\
    \tilde{\rho}_{1245} &=& \frac{1}{16} \bigg[ IIII +  q \big( ZXXZ + XYYX \big) + q^2 ~ YZZY\bigg],\nonumber\\
    \tilde{\rho}_{1234} &=& \frac{1}{16} \bigg[ IIII + q\big( XZZX+ YXXY \big)+  q^2 ZYYZ \bigg],\nonumber\\
    \tilde{\rho}_{1235} &=& \frac{1}{16}\bigg[ IIII + XXYY + q^2 \big(YYZZ + ZZXX \big) \bigg].\nonumber\\
\end{eqnarray}
For each of the above states, the  stabilizer group \(\mathcal{S}_{\bar{\mathcal{A}}_1}\) of the rest \(\bar{\mathcal{A}}_1\) has four elements and therefore rank \(2\). For \(\tilde{\rho}_{2345}\) and \(\tilde{\rho}_{1345}\), one of the two errors commutes with every element of \(\mathcal{S}_{\bar{\mathcal{A}}_1}\), while the other error anti-commutes with some elements of \(\mathcal{S}_{\bar{\mathcal{A}}_1}\). Hence, Point~\ref{pt:second} holds for both errors, and from Eq.~(\ref{eq:fibar}), \(F_{\bar{\mathcal{A}}_1} = 1+q\). On the other hand, the state \(\tilde{\rho}_{1245}\) and \(\tilde{\rho}_{1234}\) are in Case~\ref{case:2d}, therefore from Eq.~(\ref{eq:reduce_state_F_case}), we get \(F_{\bar{\mathcal{A}}_1} = 2q = 2-4p\) for \(0\le p \le 1/2\). The state \(\tilde{\rho}_{1235}\) is in Case~\ref{case:2c}, hence in this case, \(F_{\bar{\mathcal{A}}_1} = 1+q^2 = 1+ (1-2p)^2\).

Using \(\Delta = F_G-F_{\mathcal{A}_1}-F_{\bar{\mathcal{A}}_1}\), the noiseless gap is \(4-0-2=2\) for every bipartition, and after the noise, we obtain the gaps listed in the Table.~\ref{tab:513}. In agreement with Theorem.~\ref{the:two_ind_noise}, the gaps of \(1|2345\) and \(2|1345\) decrease by \(2p\), and the gaps of \(3|1245\) and \(5|1234\), for which Point~\ref{pt:third} holds, and gaps do not change. The gap of \(4|1235\), for which Point~\ref{pt:third} fails, decreases by \(4p^2\).

\begin{table}[h]
    \centering
    \begin{tabular}{|c|c|c|c|c|}
        \hline
        $\mathcal{A}_1|\mathcal{A}_2$ & $F_{\mathcal{A}_1}$ & $F_{\mathcal{A}_2}$ & $\Delta$ before & $\Delta$ after \\
        \hline
        $1|2345$ & $0$ & $2-2p$      & $2$ & $2-2p$ \\
        $2|1345$ & $0$ & $2-2p$   & $2$ & $2-2p$ \\
        $3|1245$ & $0$ & $2-4p$   & $2$ & $2$ \\
        $4|1235$ & $0$ & $1+ (1-2p)^2$ & $2$ & \(2-4p^2\)\\
        \(5|1234\) & \(0\) & \(2-4p\) & \(2\) & \(2\)\\
        \hline
    \end{tabular}
    \caption{Gaps of the five bipartitions $i|\mathrm{rest}$ of the \([[5,1,3]]\) code state before and after the errors \(E_1=X_1\) and \(E_2=X_2\), for \(0\le p\le \frac{1}{2}\) \((F_G=4-4p)\). For $\frac{1}{2}<p\le1$, $p$ is replaced by $1-p$.}
    \label{tab:513}
\end{table}
From Table.~\ref{tab:513}, we observe that the gaps of three bipartitions decrease after the action of noise. Therefore, a decrease in the gap alone is not sufficient to identify the noisy qubits. However, the magnitudes of these decreases are different. In particular, for \(0<p<1/2\), we have \(2p>4p^2\), whereas for \(1/2<p<1\), we have \(2(1-p)>4(1-p)^2\). Interestingly, this property holds for every possible pair of noisy qubits of the \([[5,1,3]]\) code state, irrespective of the types of Pauli errors acting independently with the same probability. For any \(E_i\) and \(E_j\) and \(0<p< \frac{1}{2}\), the gaps of the two noisy qubits decrease by \(2p\), the gap of exactly one other qubit decreases by \(4p^2\), and the remaining two gaps do not change. The types of the errors only decide which qubit shows the smaller decrease. Thus, in both regions (at \(p=\frac{1}{2}\), the three reductions coincide), the two noisy qubits can be identified from the two largest reductions in the Clifford ergotropic gap, as in Step~\ref{protocol:i_rest}, without knowing the locations and types of the errors. But single-error syndrome decoding may incorrectly identify both the location and the type of an error when two errors occur simultaneously, because \(X_1X_2\) and \(Z_4\) produce the same syndrome for the \([[5,1,3]]\) code. Note that in the entire protocol, we assumed the availability of multiple copies of noisy quantum codes with the same errors. Although this illustrates the strength of the prescription for errors on the first and second qubits, it can be easily checked that a similar procedure works even when the Pauli noise disturbs any arbitrary two qubits. 

 If the Pauli errors happen on any two qubits of  \([[7,1,3]]\) code \cite{Devitt2013}, our method can also detect them as described for the \([[5,1,3]]\) code. If the errors chosen from the set \(\{X,Y\}\) occur on the stabilizer group of the Greenberger--Horne--Zeilinger state  \(|\text{GHZ}_3\rangle\), we can again detect them by using our protocol, although it fails if the error is of \(Z\)-type. For this situation, we can rotate the state by a local unitary and pursue the same procedure.   

The types of the errors can be found by a syndrome measurement, in which all generators of \(\mathcal{S}\) are measured \cite{gottesman1997,Nielsen2000}. The outcome is \(``+"\) if a generator commutes with the error and \(``-"\) if it anti-commutes, and the list of outcomes is called the syndrome. The syndrome alone is not enough for two errors, because  in our example, \(X_1X_4\) and \(Z_4\) have the same syndrome in the \([[5,1,3]]\) code. But when the two noisy qubits are known from the gaps, then from syndrome measurement we get the types of both errors~\cite{Grassl1997}.

\section{Global ergotropic capacity as a witness for  absolute stabilizer states}
\label{sec:ergocapastab}

We now investigate whether the global Clifford ergotropic capacity can distinguish absolute stabilizer (ASTAB) states which remain stabilizer state under every unitary. From the stabilizer (STAB) states that are not ABSTAB, which can be transformed to non-stabilizer states by some unitary~\cite{Michael2026}. Let us consider a two-qubit stabilizer state \(\rho_{2}\), whose eigenvalues are arranged in descending order, i.e., \(\lambda_1\geq\lambda_2\geq\lambda_3\geq \lambda_4\),  satisfying the normalization condition, \(\sum_{i=1}^4 \lambda_i =1\). Our goal is to derive an upper bound of ergotropic capacity for STAB and ASTAB states using Eq.~(\ref{eq:FG}). To evaluate the upper bound of Eq.~(\ref{eq:FG}), we first calculate the upper bound of the quantity 
\begin{eqnarray}
   E^{(m)}&=&\big|\Tr(\rho_{2}P_1^{(m)})| + |\Tr(\rho_{2}P_2^{(m)})\big|\nonumber\\&=& s \Tr(\rho_{2}P_1^{(m)}) + t \Tr(\rho_{2} P_2^{(m)})\nonumber\\
   &=& \Tr\big[\rho_{2} (s P_1^{(m)} + t P_2^{(m)})\big]
\end{eqnarray}
where \(s=\text{sign}[\Tr(\rho_{2} P_1^{(m)})]\) and \(t=\text{sign}[\Tr(\rho_{2} P_2^{(m)})]\). Now, we define \(K = s P_1^{(m)} + t P_2^{(m)}\). Because \(P_1^{(m)}\) and \(P_2^{(m)}\) commute with each other, they have a common eigenbasis, and the eigenvalues for both operators are \(\pm 1\). Therefore, the list of eigenvalues of \(K\) are \(\{2,0,0,-2\}\). For a fixed spectrum of $\rho_2$, $\mathrm{Tr}(\rho_2 K)$ is maximized when the largest eigenvalue of $\rho_2$ is multiplied by the largest eigenvalue of $K$~\cite{Bhatia2007}. Therefore for each \(m\), this gives \(\Tr(\rho_{2} K)\leq 2(\lambda_1-\lambda_4)\) and  as a result, we obtain 
\begin{eqnarray}
  F_G(\rho_2) &=& \max_{(P^{(m)}_1,P^{(m)}_2)  \in \mathcal{M}^{LC}_2}\bigg(\big|\Tr[\rho_{2}P^{(m)}_1]\big| \nonumber \\
  &&~~~~~~~~\qquad+ \big|\Tr[\rho_{2}P^{(m)}_2]\big|\bigg)\nonumber\\
  &\leq& 2(\lambda_1-\lambda_4).
\end{eqnarray}
In order to calculate the upper bound of Eq.~(\ref{eq:FG}) for ASTAB states, 
we note that the eigenvalues of   \(\rho_{2}\) follow further conditions in Ref.~\cite{Michael2026}, given by 
\begin{eqnarray}
   && \frac{1-\sqrt{3}}{2}\lambda_1 + \frac{1+\sqrt{3}}{2}\lambda_4 \geq 0 ,\, \text{and} \nonumber\\
  &&  \frac{1-\sqrt{5}}{4}(\lambda_1+\lambda_2) +  \frac{1+\sqrt{5}}{4}(\lambda_3+\lambda_4)\geq 0.
  \label{eq:ASTAB_const}
\end{eqnarray}
Combining Eq.~(\ref{eq:ASTAB_const}) with the normalization condition, we obtain
\begin{eqnarray}
\lambda_1 \leq  (2 + \sqrt{3})\lambda_4, \, \,\text{and}\, \, 
\lambda_1 + \lambda_2 \leq \frac{1+\sqrt{5}}{2 \sqrt{5}}.    \label{eq:upper_bound_lambda}
\end{eqnarray}
Since \(\lambda_2\geq\lambda_4\) and \(\lambda_3\geq\lambda_4\),   by using normalization, we immediately have
\(\lambda_1 + 3 \lambda_4 \leq 1\) and using Eq.~(\ref{eq:upper_bound_lambda}), we get \(\lambda_1\leq \frac{c}{c+3}\), where \(c=2+\sqrt{3}\). Thus, using Eq.~(\ref{eq:upper_bound_lambda}), we get \(\lambda_1-\lambda_4\le \frac{c-1}{c+3}\), which is reached for  \(\lambda_1=\frac{c}{c+3}\), and \(\lambda_2=\lambda_3=\lambda_4=\frac{1}{c+3}\).  Consequently, for the ASTAB state, 
\begin{eqnarray}
F_G(\rho_2) &=&\max_{(P^{(m)}_1,P^{(m)}_2)  \in \mathcal{M}^{LC}_2}\bigg(\big|\Tr[\rho_{2}P^{(m)}_1]\big| \nonumber\\
&&~~\qquad + \big|\Tr[\rho_{2}P^{(m)}_2]\big|\bigg)\nonumber\\&&\leq 2(\lambda^{\text{max}}_1-\lambda^{\text{min}}_4),\nonumber\\
    &&=\frac{2+4\sqrt{3}}{11}.
\end{eqnarray}
Therefore, the global ergotropic capacity for the ASTAB state is upper bounded by
\begin{eqnarray}
    C_{\mathcal{C}}^G(\rho_{_2}^{ASTAB},H^\xi) \leq \frac{2(2+4\sqrt{3})}{11}.
\end{eqnarray}

This bound provides a sufficient criterion for distinguishing STAB states from ASTAB ones. In particular, if we calculate the global capacity, \( C_{\mathcal{C}}^G(\rho_{_2}, H^\xi)\) from a sample of STAB states, and if it is higher than \(\frac{2(2+4\sqrt{3})}{11}\), we can conclude that the state cannot be an ASTAB state. In Fig.~\ref{fig:stab_astab_capacity}(b), we plot the STAB and ASTAB with blue and red dots and witness is presented by dashed line.

\emph{Single qubit case.} Let us discuss whether a single-qubit state is STAB or ASTAB from the sample of stabilizer states. Any single-qubit state can be written as
\(\rho_1 =\frac{1}{2}(I + r_x \sigma_x + r_y \sigma_y + r_z \sigma_z)\), with \(r=\sqrt{r_x^2+r_y^2+r_z^2}\le 1\). Using Eq.~(\ref{eq:CG_closed}), the Clifford capacity for a single qubit system is given by \(C_\mathcal{C}^G(\rho_1,H^\xi)=2 \max\{|r_x|,|r_y|,|r_z|\}\) \cite{maity2026}. Since $|r_i|\le r$ for $i=x,y,z$, we obtain $C^G_{\mathcal{C}}(\rho_1,H^\xi)\le 2r$. For the ASTAB state, the Bloch vector satisfies the condition \(r_x^2+r_y^2+r_z^2\le \frac{1}{3}\implies r\le \frac{1}{\sqrt{3}}\) \cite{Michael2026,Ayan2024}. Therefore, for the ASTAB state, Clifford capacity is upper bounded by \(C_\mathcal{C}^G(\rho^{\text{ASTAB}}_1,H^\xi)\le \frac{2}{\sqrt{3}}\). Thus if \(C_\mathcal{C}^G(\rho_1,H^\xi)> \frac{2}{\sqrt{3}}\), \(\rho_1\notin \)ASTAB. 

To visualize the conditions, we numerically simulate \(10^4\) Haar random two-qubit states admixed with white noise and compute the robustness of magic~\cite{Howard2017,Hamaguchi2024}, a measure of nonstabilizerness. If magic vanishes, we conclude that they are stabilizer states. For these classes of states, we now check the effectiveness of global ergotropic capacity for detecting the set of non-ASTAB states and plot it against the purity of the states in Fig.~\ref{fig:stab_astab_capacity}. The horizontal dashed lines at \(\frac{2}{\sqrt{3}}\) for a single-qubit and \(\frac{2(2 + 4 \sqrt{3})}{11}\) for two-qubits behave as  witnessed for ASTAB. Specifically, the states above the line are the stabilizer states which are not ASTAB while all the ASTAB states lie below the line. We check whether the states are ASTAB or not by using Eq. (\ref{eq:ASTAB_const}) (marked as red dots). We find that the percentage of non-ASATB states detected by our criteria is \(40.42\%\) and \(32.21\%\) for single- and two-qubit states, respectively.

\begin{figure}
 \centering
 \includegraphics[width=\linewidth]{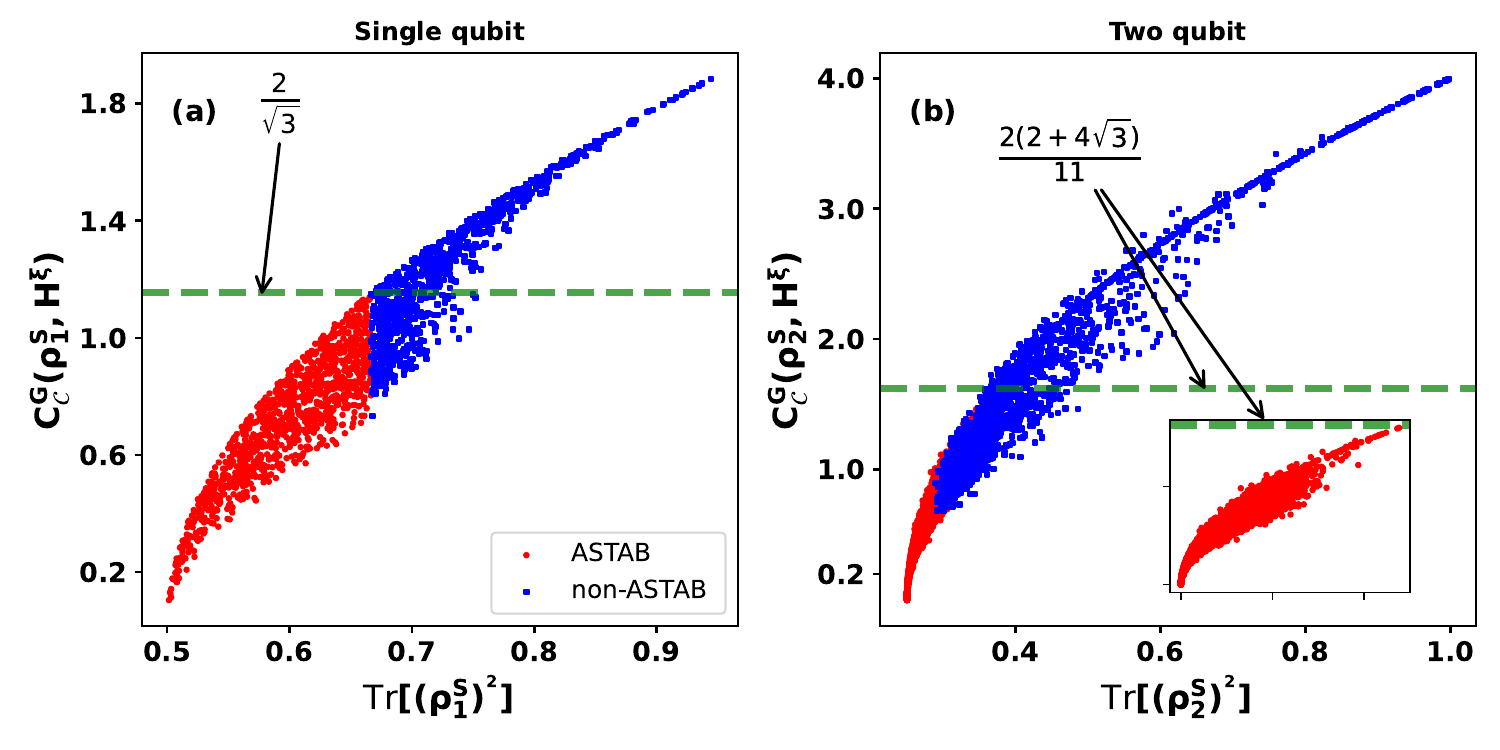}
 \caption{Global Clifford ergotropic capacity $C_{\mathcal C}^G(\rho_n^S,H)$ as a function of the purity $\operatorname{Tr}[(\rho_n^S)^2]$ for single-qubit (left) and two-qubit (right) STAB states. Red circles represent ASTAB states, while blue squares represent STAB states that do not belong to ASTAB. The green dashed horizontal lines indicate the upper bounds $2/\sqrt{3}$ and $2(2+4\sqrt{3})/11$, respectively. The inset in the right panel shows an enlarged view of the ASTAB data.}
 \label{fig:stab_astab_capacity}
\end{figure}

\section{Connecting Global ergotropy capacity with entanglement via correlation functions}
\label{sec:GCECbipartite}

We show that the global Clifford ergotropic capacity and the Clifford ergotropic gap can be expressed in terms of correlation functions, which can detect entanglement in two-qubit systems.

Let us consider an arbitrary two-qubit state written in the Pauli basis as
\begin{eqnarray}
    \rho_{2} &=& \frac{1}{4}[I_4 + \sum_{i=1}^3 a_i \sigma_i \otimes I_2 + \sum_{i=1}^3 b_i I_2 \otimes\sigma_i
  + \sum_{i,j=1}^3 T_{ij}\sigma_i\otimes\sigma_j],\nonumber\\
    \label{eq:two_qubit_state}
\end{eqnarray}
where \(a_i=\Tr(\rho_{2} \sigma_i\otimes I)\) and \(b_i=\Tr(\rho_{2} I\otimes\sigma_i)\) are the Bloch vector components of the subsystems \(\mathcal{A}_1\) and \(\mathcal{A}_2\), respectively, while   \(T_{ij} = \Tr(\rho_{2} \sigma_i\otimes \sigma_j)\) denotes the elements of the correlation matrix \(T\) between the two subsystems~\cite{horodecki96}.
Using Eqs.~(\ref{eq:FG}) and (\ref{eq:kergo_simplification}), the ergotropic gap for \(\rho_2\) can be written as 
\begin{eqnarray}
    \Delta_{\mathcal{C}}^2(\rho_{2} ,H^\xi) &=& F_G(\rho_2) - A - B,
    \label{eq:2_party_gap}
\end{eqnarray}
where \(A=\max_{i} |a_i|\), \(B=\max_{i} |b_i|\). Similarly, from Eq.~(\ref{eq:CG_closed}), the global Clifford ergotropic capacity is given by \(C_\mathcal{C}^G(\rho_2 H^\xi) = 2 F_G(\rho_2)\).

For two-qubit systems, each element \(\mathcal{M}_2\) consists of two independent and commuting Pauli strings. Depending on the form of the Pauli string, any \(2\)-tuple \((P_1^{(m)},P_2^{(m)}) \in \mathcal{M}_2\)  can be grouped into four types:  - (\(a\)) Both Pauli strings are local, i.e., \( ((P_1^{(m)},P_2^{(m)}) =(I_2 \otimes \sigma_i\), \(\sigma_j \otimes I_2)\) and we denote the corresponding subset by \(\mathcal{M}_2^{LL}\). (\(b\)) Both Pauli strings are global Pauli operators, i.e., \((P_1^{(m)},P_2^{(m)}) =(\sigma_i \otimes \sigma_j, \sigma_k \otimes \sigma_l)\)  \text{with} \(i\neq k ~\text{and} ~j\neq l\) and forming the subset  \(\mathcal{M}_2^{CC}\). (\(c\)) One Pauli string is local in the first subsystem, and the other is global, i.e., \((P_1^{(m)},P_2^{(m)}) =(\sigma_i \otimes I_2,\sigma_i \otimes \sigma_j)\) and denoted by the corresponding subset \(\mathcal{M}_{2}^{LC}\) and (\(d\)) the remaining case, i.e., (\(I_2 \otimes \sigma_j\), \(\sigma_i \otimes \sigma_j\)) and this type of set is denoted by \(\mathcal{M}_2^{CL}\). These four sets together form all possibilities, i.e., \(\mathcal{M}_2 = \mathcal{M}_2^{LL}\cup\mathcal{M}_2^{CC}\cup\mathcal{M}_2^{LC}\cup\mathcal{M}_2^{CL}\). Therefore,  the first part of Eq.~(\ref{eq:2_party_gap}), \(F_G(\rho_2)=\max_{(P^{(m)}_1,P^{(m)}_2)  \in \mathcal{M}_2}(\big|\Tr[\rho_{_2}P^{(m)}_1]\big| + \big|\Tr[\rho_{_2}P^{(m)}_2]\big|)\) comes from four possible ways, which are as follows: 
\begin{enumerate}
    \item When \((P^{(m)}_1, P^{(m)}_2) \in \mathcal{M}_2^{LL}\), the corresponding maximization becomes
    \begin{eqnarray}
        F_{LL}&=&\max_{(P^{(m)}_1,P^{(m)}_2)  \in \mathcal{M}^{LL}_2}\big(\big|\Tr[\rho_{_2}P^{(m)}_1]\big| + \big|\Tr[\rho_{_2}P^{(m)}_2]\big|\big)\nonumber\\
        &=&\max_{(I_2 \otimes \sigma_j,\sigma_i \otimes I_2)\in \mathcal{M}_2^{LL}} \big( \big|\Tr[\rho_{_2}\sigma_i\otimes I_2]\big| \nonumber \\&~& ~~~~~~~~~~~~~~~~~~~~~~~~~~~~~~~+~\big|\Tr[\rho_{_2}I_2\otimes \sigma_j]\big|\big)\nonumber\\
        &=& \max_{i,j\in\{x,y,z\}}\big(\big|\Tr[\rho_{\mathcal{A}_1}\sigma_i]\big| + \big|\Tr[\rho_{\mathcal{A}_2}\sigma_j]\big|\big)\nonumber\\
        &=& \max_{i\in\{x,y,z\}}{|a_i|} + \max_{j\in\{x,y,z\}}{|b_j|}.
    \end{eqnarray}
 
  \item For \((P^{(m)}_1,P^{(m)}_2)\in \mathcal{M}_2^{CC}\), following maximization leads to
  \begin{eqnarray}
      F_{CC}&=&\max_{(P^{(m)}_1,P^{(m)}_2)  \in \mathcal{M}^{CC}_2}\big(\big|\Tr[\rho_{_2}P^{(m)}_1]\big| + \big|\Tr[\rho_{_2}P^{(m)}_2]\big|\big)\nonumber\\
      &=& \max_{(\sigma_i\otimes\sigma_j,\sigma_k\otimes\sigma_l)  \in \mathcal{M}^{CC}_2}\big(\big|\Tr[\rho_{_2}\sigma_i\otimes\sigma_j]\big|\nonumber\\
      &&~~~~~~~~~~~~~\quad+ \big|\Tr[\rho_{_2}\sigma_k\otimes\sigma_l]\big|\big)\nonumber\\
      &=& \max_{i\neq k,j\neq l}\big(|T_{ij}| + |T_{kl}|).
      \label{eq:L_CC}
  \end{eqnarray}
  From the second line to the third line, we use the fact that if \(i\neq k\) and \(j\neq l\),  \(\sigma_i\otimes\sigma_j\) and \(\sigma_l\otimes\sigma_l\) commute with each other, i.e.,\([\sigma_i\otimes\sigma_j,\sigma_l\otimes\sigma_l]=0, ~\forall i\neq k, j\neq l\) .
    \item For the subset \(\mathcal{M}_2^{LC}\), we obtain
    \begin{eqnarray}
        &&F_{LC}=\max_{(P^{(m)}_1,P^{(m)}_2)  \in \mathcal{M}^{LC}_2}\big(\big|\Tr[\rho_{_2}P^{(m)}_1]\big| + \big|\Tr[\rho_{_2}P^{(m)}_2]\big|\big)\nonumber\\
        &&= \max_{(\sigma_i\otimes I_2,\sigma_i\otimes\sigma_j)  \in \mathcal{M}^{LC}_2}\big(\big|\Tr[\rho_{_2} \sigma_i \otimes I_2] \big| + \big|\Tr[\rho_{_2} \sigma_i \otimes \sigma_j] \big|\big) \nonumber\\
        &&= \max_{i,j\in\{x,y,z\}}(|a_i| + |T_{ij}|).
    \end{eqnarray}
    
    \item Similarly, for  the subset \(\mathcal{M}_2^{CL}\), we get
    \begin{eqnarray}
        F_{CL} = \max_{i,j\in\{x,y,z\}}(|b_i| + |T_{ij}|).
    \end{eqnarray}
\end{enumerate}
Combining these four expressions, we can write  
\(F_G(\rho_2)=\max\{F_{LL},F_{CC},F_{LC},F_{CL}\}\). This expression shows that the global Clifford ergotropic capacity is determined by the local Bloch vectors and the correlation matrix, or a combination of both.

We now determine the range of the ergotropic gap \(\Delta^2_{\mathcal{C}}(\rho_{_2},H)\). For any two-qubit state, the parameters satisfy the condition \(-1\leq a_i\leq 1\), \(-1\leq b_i\leq 1\) and \(-1\leq T_{ij}\leq 1\) which imply that \(\Tr[\rho_{_2}P]\leq1\) for every Pauli string \(P\in\mathcal{P}_N\). Since, in the expression of \(F_G(\rho_2)\), there is a sum of only two expectation values of the Pauli string, we have  \(F_G(\rho_2)\leq 2\). The minimum value of \(F_G(\rho_2)\) is achieved by \(F_{\text{min}}= \max_i |a_i| +\max_i|b_i|\) when the state is separable. Using these two boundaries, the range of \(F_G(\rho_2)\) is
\begin{eqnarray}
   && (\max_i |a_i| +\max_i|b_i|) \leq F \leq 2\nonumber\\
   &\implies& 0\leq \Delta^2_{\mathcal{C}}(\rho_{_2}, H^\xi)\leq 2.
   \label{eq:gap_range_2}
\end{eqnarray}
So, there are different possibility of \(\Delta^2_{\mathcal{C}}(\rho_{_2},H^\xi)\) for different value of \(F_G(\rho_2)\) which are as follows:
\begin{enumerate}
    \item  If \(F_G(\rho_2)=F_{LL}\), then \(\Delta^2_{\mathcal{C}}(\rho_{_2},H^\xi)=0\).
    \item  Now we find the range of \(\Delta^2_{\mathcal{C}}(\rho_{_2},H^\xi)\) when \(F_G(\rho_2)=F_{LC}\). Every value \(|a_i|+|T_{ij}|\) can be written as
    \begin{eqnarray}
        |a_i|+|T_{ij}|\leq A+ |T_{ij}|\leq A +1,
    \end{eqnarray}
where, we use that \(|T_{ij}|=|\Tr[\rho_{_2}\sigma_i\otimes \sigma_j]|\leq 1\). Therefore, \(F_{LC}=\max_{ij} (|a_i|+|t_{ij}|)\leq A+1\) which implies that 
\begin{eqnarray}
    \Delta^2_{\mathcal{C}}(\rho_{_2},H^\xi) &=& F_{LC}- A-B\nonumber\\
    &\leq& A+1-A-B\nonumber\\
    &=& 1-B\nonumber\\
    &\leq& 1.
    \label{eq:gap_loc_glo_2}
\end{eqnarray}
The similar result happen when \(F=F_{CL}\).
\end{enumerate}
Thus, using Eqs.~(\ref{eq:gap_range_2}) and (\ref{eq:gap_loc_glo_2}), we can tell that  if \(\Delta_{\mathcal{C}}^2(\rho_{_2},H^\xi)>1\), the maximization in \(F_G(\rho_2)\) comes from the subset \(\mathcal{M}_2^{CC}\), i.e., \(\Delta^2_{\mathcal{C}}(\rho_2, H^\xi)>1 \implies F_G(\rho_2)=F_{CC}\). In this regime, the global Clifford ergotropic capacity depends only on the elements of the correlation matrix. These observations can lead to the criteria of entanglement for a certain class of two-qubit states.

\subsubsection{Global capacity as entangled witness}
 Let us first consider the class of two-qubit states \(\rho_{_2}\) for which \(F_G(\rho_2)=F_{CC}\), which implies that using Eq.~(\ref{eq:CG_closed}), we can write the global capacity of this type of states as
\begin{eqnarray}
    C_{\mathcal C}^G(\rho_{2},H) &=& 2 F_{CC}\nonumber\\
    &=& 2 \max_{i\neq k,j\neq l}(|T_{ij}|+|T_{kl}|).
    \label{eq:cap_2_qubit}
\end{eqnarray}
To establish an entanglement criterion in terms of global Clifford ergotropic capacity, we first determine its upper bound for separable states within this class. Any two-qubit separable state can be written as
\begin{eqnarray}
    \rho_{_2}^{\text{sep}} &=& \sum_{\lambda} p_{_\lambda}\rho_{\mathcal{A}_1}^{\lambda} \otimes \rho_{\mathcal{A}_2}^{\lambda}\nonumber\\
    \text{with} &~& \rho_{\mathcal{A}_1}^{\lambda} =\frac{1}{2}(I_2+\vec{r}^\lambda.\vec{\sigma})\nonumber\\\text{and}&~&\rho_{\mathcal{A}_2}^{\lambda} =\frac{1}{2}(I_2+\vec{s}^\lambda.\vec{\sigma})
    \label{eq:mix_sep_2}
\end{eqnarray}
where \(|\vec{r}^\lambda|\leq 1\) and \(|\vec{s}^\lambda|\leq 1\). Now in terms of the Bloch vectors, coefficients in Eq.~(\ref{eq:mix_sep_2}) can be rewritten  as
\begin{eqnarray}
    \rho_{_2}^{\text{sep}} &=& \frac{1}{4}\big[I_4 + \sum_i \big(\sum_\lambda p_{\lambda} r_i^\lambda\big)\sigma_i\otimes I_2 \nonumber\\
    &+& \sum_j \big(\sum_\lambda p_{\lambda} s_j^\lambda\big)I_2\otimes\sigma_j + \sum_{ij}\big(\sum_{\lambda}p_\lambda r_i^\lambda s_j^\lambda\big)\sigma_i\otimes\sigma_j.\nonumber\\
\end{eqnarray}
Using Eq.~(\ref{eq:two_qubit_state}), for separable states, we can write \(a_i = \sum_\lambda p_{\lambda} r_i^\lambda\),  ~\(b_i =\sum_\lambda p_{\lambda} s_j^\lambda \) and \(T_{ij}=\sum_{\lambda}p_\lambda r_i^\lambda s_j^\lambda\). 

To evaluate the range of \(\Delta^2_{\mathcal{C}}(\rho_{_2},H^\xi)\), we first calculate the sum of \(|T_{ij}|\) and \(|T_{kl}|\) as
\begin{eqnarray}
    |T_{ij}| + |T_{kl}| &=&\big|\sum_{\lambda}p_\lambda r_i^\lambda s_j^\lambda\big| + \big|\sum_{\lambda}p_\lambda r_k^\lambda s_l^\lambda\big|\nonumber\\
    &\leq& \sum_\lambda p_\lambda \big(|r_i^\lambda s_j^\lambda| +|r_k^\lambda s_l^\lambda|\big)\nonumber\\
    &=& \sum_\lambda p_\lambda \big(|r_i^\lambda ||s_j^\lambda| +|r_k^\lambda|| s_l^\lambda|\big)\nonumber\\
    &\leq& \sum_\lambda p_\lambda \sqrt{{r_i^\lambda}^2 + {r_k^\lambda}^2} \sqrt{{s_j^\lambda}^2 + {s_l^\lambda}^2}.
\end{eqnarray}
We know that for \(i\neq k\) and \(j\neq l\), both the terms \(\sqrt{{r_i^\lambda}^2 + {r_k^\lambda}^2}\leq 1\) and \(\sqrt{{s_j^\lambda}^2 + {s_l^\lambda}^2}\leq 1\). Using these two conditions, we get 
\(|T_{ij}| + |T_{kl}| \leq 1.\)
Therefore, we obtain  \(F_{CC}(\rho_2^{\text{sep}})\le1\). Consequently, for the separable states belonging to the class \(F_{G}(\rho_2)=F_{CC}\), the global capacity satisfies
\( C_{\mathcal C}^G(\rho_{2}^{\text{sep}},H^\xi) \leq 2.\)
Hence, within this class of states,  the violation of this inequality ensures that the state \(\rho_{_2}\) is an entangled state. 

For example, let us consider the two-qubit Werner state \cite{werner1989} as
 \( \rho_{_W} = p\,|\Psi^-\rangle\langle\Psi^-|
            + \frac{1-p}{4}\,I_4 \),
 \(0\le p\le 1\),
where \(\ket{\Psi^-}=\frac{1}{\sqrt{2}}(\ket{01}-\ket{10})\), which can be written  in the Pauli basis as
\begin{eqnarray}
    \ketbra{\Psi^-} = \frac{1}{4}(I_4-\sigma_x\otimes\sigma_x - \sigma_y\otimes\sigma_y-\sigma_z\otimes \sigma_z).
    \label{eq:singlet}
\end{eqnarray}
 Using Eq.~(\ref{eq:singlet}), one can rewrite  \(\rho_{W}\)  as
\begin{eqnarray}
    \rho_{W} = \frac{1}{4}(I_4-p\sum_{i=x,y,z}\sigma_i\otimes\sigma_i).
    \label{eq:werner_pauli}
\end{eqnarray}
Comparing with Eq.~(\ref{eq:two_qubit_state}), therefore, the coefficients of
the Werner state are \(a_i=0\), \(b_i=0\) and \(T_{ij} = -p\delta_{ij}\).
Clearly, the four quantities for \(\rho_W\) are and hence \( F=\max\{0,p,p,2p\}=2p\),
which gives the global capacity as \(\Delta_{\mathcal{C}}^2(\rho_{_w},H)=4 p\).
Therefore, the entanglement criterion $C^{G}_{\mathcal C}(\rho_{_w},H)>2$ reads
 \( 4p > 2 ~~~~\Longleftrightarrow\quad p > \frac{1}{2}\).
But we know that the Werner state is entangled for $p>1/3$~\cite{werner1989}, while our criterion detects it only for $p>1/2$. Therefore using the global ergotropic capacity, we can not detect the entangle state within the range \(\frac{1}{3}<p<\frac{1}{2}\).

Note that following \textbf{Corollary 1}, a pure stabilizer state is genuine multiparty entangled if the Clifford ergotropic gap is positive in every bipartition of the state.

\section{Conclusion}
\label{sec:conclu}

Beyond the conventional ergotropy, restricting work extraction to Clifford operations, which we can classically simulate in stabilizer circuits \cite{Aaronson2004}, leads to the recently introduced notion of Clifford ergotropy
\cite{maity2026}. In particular, since Clifford operations play an important role in quantum computation and quantum error correction, it is natural to investigate whether work extraction under Clifford operations can be useful in quantum information processing tasks.

By considering a system of local  Hamiltonians, we obtained compact expressions for the global Clifford ergotropy, anti-ergotropy, and global Clifford ergotropic capacity in terms of the expectation values of Pauli strings. Furthermore, dividing the system into \(k\) partitions and allowing Clifford operations independently on each partition, we introduced the \(k\)-local Clifford ergotropic gap. For stabilizer code states, we showed that this gap can be expressed as the difference between the sum of the von-Neumann entropies of the reduced states and the global state.

We investigated whether the Clifford ergotropic gap can be used to identify the locations of errors in the stabilizer code states. For a single-qubit error, we established the conditions under which we detected the location of the error. Furthermore, we extend our analysis to the case where two independent errors act on different qubits. Interestingly,  for codes such as \([[5,1,3]]\) and \([[7,1,3]]\), we found that even when the gaps of more than two bipartitions decrease, the noisy qubits can be identified from the two largest reductions in the Clifford ergotropic gap, for equal error probabilities.

Apart from error detection, we also explored the use of global ergotropic capacity to characterize quantum states. For single- and two-qubit systems, we derived upper bounds on the global Clifford ergotropic capacity for absolute stabilizer states, the violation of which ensures that the state is not an absolute stabilizer state. Furthermore, we established a sufficient criterion for detecting entanglement in a class of two-qubit states. For pure two-qubit states which belong to this class, we also obtained an upper bound on the global Clifford ergotropic capacity and the Clifford ergotropic gap in terms of concurrence. 

A natural direction is to investigate whether the Clifford ergotropic gap can identify errors acting on more than two qubits in the presence of different noise models. Moreover, the connection between Clifford ergotropic quantities and entanglement in multipartite quantum systems remains an interesting open question.

\acknowledgements

We acknowledge support from the project entitled ``Technology Vertical - Quantum Communication'' under the National Quantum Mission of the Department of Science and Technology (DST)  (Sanction Order No. DST/QTC/NQM/QComm/$2024/2$ (G)), Government of India. SM acknowledges INFOSYS for the INFOSYS scholarship for senior students at HRI. We also thank the cluster computing facility at the Harish-Chandra Research Institute for computational support. This research was carried out and financed within the framework of the second Swiss Contribution MAPS (Grant No.~230870).  
\bibliography{ref.bib}

@article{Alicki2013,
  title = {Entanglement boost for extractable work from ensembles of quantum batteries},
  author = {Alicki, Robert and Fannes, Mark},
  journal = {Phys. Rev. E},
  volume = {87},
  issue = {4},
  pages = {042123},
  numpages = {4},
  year = {2013},
  month = {Apr},
  publisher = {American Physical Society},
  doi = {10.1103/PhysRevE.87.042123},
  url = {https://link.aps.org/doi/10.1103/PhysRevE.87.042123}
}

@article{andolina2019,
  title = {Quantum versus classical many-body batteries},
  author = {Andolina, Gian Marcello and Keck, Maximilian and Mari, Andrea and Giovannetti, Vittorio and Polini, Marco},
  journal = {Phys. Rev. B},
  volume = {99},
  issue = {20},
  pages = {205437},
  numpages = {7},
  year = {2019},
  month = {May},
  publisher = {American Physical Society},
  doi = {10.1103/PhysRevB.99.205437},
  url = {https://link.aps.org/doi/10.1103/PhysRevB.99.205437}
}

@article{santos2019,
  title = {Stable adiabatic quantum batteries},
  author = {Santos, Alan C. and \ifmmode \mbox{\c{C}}\else \c{C}\fi{}akmak, Bar\ifmmode \imath \else \i \fi{}\ifmmode \mbox{\c{s}}\else \c{s}\fi{} and Campbell, Steve and Zinner, Nikolaj T.},
  journal = {Phys. Rev. E},
  volume = {100},
  issue = {3},
  pages = {032107},
  numpages = {8},
  year = {2019},
  month = {Sep},
  publisher = {American Physical Society},
  doi = {10.1103/PhysRevE.100.032107},
  url = {https://link.aps.org/doi/10.1103/PhysRevE.100.032107}
}

@article{srijon2020,
  title = {Enhancement in the performance of a quantum battery by ordered and disordered interactions},
  author = {Ghosh, Srijon and Chanda, Titas and Sen(De), Aditi},
  journal = {Phys. Rev. A},
  volume = {101},
  issue = {3},
  pages = {032115},
  numpages = {11},
  year = {2020},
  month = {Mar},
  publisher = {American Physical Society},
  doi = {10.1103/PhysRevA.101.032115},
  url = {https://link.aps.org/doi/10.1103/PhysRevA.101.032115}
}

@article{Le2018,
  title = {Spin-chain model of a many-body quantum battery},
  author = {Le, Thao P. and Levinsen, Jesper and Modi, Kavan and Parish, Meera M. and Pollock, Felix A.},
  journal = {Phys. Rev. A},
  volume = {97},
  issue = {2},
  pages = {022106},
  numpages = {9},
  year = {2018},
  month = {Feb},
  publisher = {American Physical Society},
  doi = {10.1103/PhysRevA.97.022106},
  url = {https://link.aps.org/doi/10.1103/PhysRevA.97.022106}
}

@article{Ferraro2018,
  title = {High-Power Collective Charging of a Solid-State Quantum Battery},
  author = {Ferraro, Dario and Campisi, Michele and Andolina, Gian Marcello and Pellegrini, Vittorio and Polini, Marco},
  journal = {Phys. Rev. Lett.},
  volume = {120},
  issue = {11},
  pages = {117702},
  numpages = {6},
  year = {2018},
  month = {Mar},
  publisher = {American Physical Society},
  doi = {10.1103/PhysRevLett.120.117702},
  url = {https://link.aps.org/doi/10.1103/PhysRevLett.120.117702}
}

@article{Santos2020,
   author = {Alan C. Santos and Andreia Saguia and Marcelo S. Sarandy},
   doi = {10.1103/PhysRevE.101.062114},
   issn = {2470-0045},
   issue = {6},
   journal = {Physical Review E},
   month = {6},
   pages = {062114},
   title = {Stable and charge-switchable quantum batteries},
   volume = {101},
   year = {2020}
}

@article{Crescente2020,
  title = {Ultrafast charging in a two-photon Dicke quantum battery},
  author = {Crescente, Alba and Carrega, Matteo and Sassetti, Maura and Ferraro, Dario},
  journal = {Phys. Rev. B},
  volume = {102},
  issue = {24},
  pages = {245407},
  numpages = {12},
  year = {2020},
  month = {Dec},
  publisher = {American Physical Society},
  doi = {10.1103/PhysRevB.102.245407},
  url = {https://link.aps.org/doi/10.1103/PhysRevB.102.245407}
}

@article{Dou2022,
  title = {Extended Dicke quantum battery with interatomic interactions and driving field},
  author = {Dou, Fu-Quan and Lu, You-Qi and Wang, Yuan-Jin and Sun, Jian-An},
  journal = {Phys. Rev. B},
  volume = {105},
  issue = {11},
  pages = {115405},
  numpages = {13},
  year = {2022},
  month = {Mar},
  publisher = {American Physical Society},
  doi = {10.1103/PhysRevB.105.115405},
  url = {https://link.aps.org/doi/10.1103/PhysRevB.105.115405}
}

@article{Hu2022,
   author = {Chang-Kang Hu and Jiawei Qiu and Paulo J P Souza and Jiahao Yuan and Yuxuan Zhou and Libo Zhang and Ji Chu and Xianchuang Pan and Ling Hu and Jian Li and Yuan Xu and Youpeng Zhong and Song Liu and Fei Yan and Dian Tan and R Bachelard and C J Villas-Boas and Alan C Santos and Dapeng Yu},
   doi = {10.1088/2058-9565/ac8444},
   issn = {2058-9565},
   issue = {4},
   journal = {Quantum Science and Technology},
   month = {10},
   pages = {045018},
   title = {Optimal charging of a superconducting quantum battery},
   volume = {7},
   year = {2022}
}

@article{Rossini2020,
  title = {Quantum Advantage in the Charging Process of Sachdev-Ye-Kitaev Batteries},
  author = {Rossini, Davide and Andolina, Gian Marcello and Rosa, Dario and Carrega, Matteo and Polini, Marco},
  journal = {Phys. Rev. Lett.},
  volume = {125},
  issue = {23},
  pages = {236402},
  numpages = {6},
  year = {2020},
  month = {Dec},
  publisher = {American Physical Society},
  doi = {10.1103/PhysRevLett.125.236402},
  url = {https://link.aps.org/doi/10.1103/PhysRevLett.125.236402}
}

@article{Campaioli2024,
  title = {Colloquium: Quantum batteries},
  author = {Campaioli, Francesco and Gherardini, Stefano and Quach, James Q. and Polini, Marco and Andolina, Gian Marcello},
  journal = {Rev. Mod. Phys.},
  volume = {96},
  issue = {3},
  pages = {031001},
  numpages = {30},
  year = {2024},
  month = {Jul},
  publisher = {American Physical Society},
  doi = {10.1103/RevModPhys.96.031001},
  url = {https://link.aps.org/doi/10.1103/RevModPhys.96.031001}
}

@misc{samanta2026,
      title={Hierarchies of Gaussian multimode entanglement from thermodynamic quantifiers}, 
      author={Mrinmoy Samanta and Sudipta Mondal and Ayan Patra and Saptarshi Roy and Aditi Sen De},
      year={2026},
      eprint={2602.18816},
      archivePrefix={arXiv},
      primaryClass={quant-ph},
      url={https://arxiv.org/abs/2602.18816}, 
}

@article{Binder2015,
   author = {Felix C Binder and Sai Vinjanampathy and Kavan Modi and John Goold},
   doi = {10.1088/1367-2630/17/7/075015},
   issn = {1367-2630},
   issue = {7},
   journal = {New Journal of Physics},
   month = {7},
   pages = {075015},
   title = {Quantacell: powerful charging of quantum batteries},
   volume = {17},
   year = {2015}
}

@article{Campaioli2017,
  title = {Enhancing the Charging Power of Quantum Batteries},
  author = {Campaioli, Francesco and Pollock, Felix A. and Binder, Felix C. and C{\'e}leri, Lucas and Goold, John and Vinjanampathy, Sai and Modi, Kavan},
  journal = {Phys. Rev. Lett.},
  volume = {118},
  issue = {15},
  pages = {150601},
  numpages = {6},
  year = {2017},
  month = {Apr},
  publisher = {American Physical Society},
  doi = {10.1103/PhysRevLett.118.150601},
  url = {https://link.aps.org/doi/10.1103/PhysRevLett.118.150601}
}

@article{Barra2019,
  title = {Dissipative Charging of a Quantum Battery},
  author = {Barra, Felipe},
  journal = {Phys. Rev. Lett.},
  volume = {122},
  issue = {21},
  pages = {210601},
  numpages = {6},
  year = {2019},
  month = {May},
  publisher = {American Physical Society},
  doi = {10.1103/PhysRevLett.122.210601},
  url = {https://link.aps.org/doi/10.1103/PhysRevLett.122.210601}
}

@article{Gherardini2020,
  title = {Stabilizing open quantum batteries by sequential measurements},
  author = {Gherardini, Stefano and Campaioli, Francesco and Caruso, Filippo and Binder, Felix C.},
  journal = {Phys. Rev. Res.},
  volume = {2},
  issue = {1},
  pages = {013095},
  numpages = {9},
  year = {2020},
  month = {Jan},
  publisher = {American Physical Society},
  doi = {10.1103/PhysRevResearch.2.013095},
  url = {https://link.aps.org/doi/10.1103/PhysRevResearch.2.013095}
}

@article{Kamin2020,
   author = {F H Kamin and F T Tabesh and S Salimi and F Kheirandish and Alan C Santos},
   doi = {10.1088/1367-2630/ab9ee2},
   issn = {1367-2630},
   issue = {8},
   journal = {New Journal of Physics},
   month = {8},
   pages = {083007},
   title = {Non-Markovian effects on charging and self-discharging process of quantum batteries},
   volume = {22},
   year = {2020}
}

@article{Carrega2020,
   author = {M Carrega and A Crescente and D Ferraro and M Sassetti},
   doi = {10.1088/1367-2630/abaa01},
   issn = {1367-2630},
   issue = {8},
   journal = {New Journal of Physics},
   month = {8},
   pages = {083085},
   title = {Dissipative dynamics of an open quantum battery},
   volume = {22},
   year = {2020}
}

@article{Ghosh2021,
  title = {Fast charging of a quantum battery assisted by noise},
  author = {Ghosh, Srijon and Chanda, Titas and Mal, Shiladitya and Sen(De), Aditi},
  journal = {Phys. Rev. A},
  volume = {104},
  issue = {3},
  pages = {032207},
  numpages = {12},
  year = {2021},
  month = {Sep},
  publisher = {American Physical Society},
  doi = {10.1103/PhysRevA.104.032207},
  url = {https://link.aps.org/doi/10.1103/PhysRevA.104.032207}
}

@article{Hovhannisyan2013,
  title = {Entanglement Generation is Not Necessary for Optimal Work Extraction},
  author = {Hovhannisyan, Karen V. and Perarnau-Llobet, Mart{\'{\i}} and Huber, Marcus and Ac{\'{\i}}n, Antonio},
  journal = {Phys. Rev. Lett.},
  volume = {111},
  issue = {24},
  pages = {240401},
  numpages = {5},
  year = {2013},
  month = {Dec},
  publisher = {American Physical Society},
  doi = {10.1103/PhysRevLett.111.240401},
  url = {https://link.aps.org/doi/10.1103/PhysRevLett.111.240401}
}

@article{Perarnau-Llobet2015,
  title = {Extractable Work from Correlations},
  author = {Perarnau-Llobet, Mart{\'{\i}} and Hovhannisyan, Karen V. and Huber, Marcus and Skrzypczyk, Paul and Brunner, Nicolas and Ac{\'{\i}}n, Antonio},
  journal = {Phys. Rev. X},
  volume = {5},
  issue = {4},
  pages = {041011},
  numpages = {14},
  year = {2015},
  month = {Oct},
  publisher = {American Physical Society},
  doi = {10.1103/PhysRevX.5.041011},
  url = {https://link.aps.org/doi/10.1103/PhysRevX.5.041011}
}

@article{Francica2017,
   author = {Gianluca Francica and John Goold and Francesco Plastina and Mauro Paternostro},
   doi = {10.1038/s41534-017-0012-8},
   issn = {2056-6387},
   issue = {1},
   journal = {npj Quantum Information},
   month = {3},
   pages = {12},
   title = {Daemonic ergotropy: enhanced work extraction from quantum correlations},
   volume = {3},
   year = {2017}
}

@article{Francica2020,
  title = {Quantum Coherence and Ergotropy},
  author = {Francica, G. and Binder, F. C. and Guarnieri, G. and Mitchison, M. T. and Goold, J. and Plastina, F.},
  journal = {Phys. Rev. Lett.},
  volume = {125},
  issue = {18},
  pages = {180603},
  numpages = {8},
  year = {2020},
  month = {Oct},
  publisher = {American Physical Society},
  doi = {10.1103/PhysRevLett.125.180603},
  url = {https://link.aps.org/doi/10.1103/PhysRevLett.125.180603}
}

@article{Touil2022,
   author = {Akram Touil and Barış Çakmak and Sebastian Deffner},
   doi = {10.1088/1751-8121/ac3eba},
   issn = {1751-8113},
   issue = {2},
   journal = {Journal of Physics A: Mathematical and Theoretical},
   month = {1},
   pages = {025301},
   title = {Ergotropy from quantum and classical correlations},
   volume = {55},
   year = {2022}
}

@article{Rossini2019,
  title = {Many-body localized quantum batteries},
  author = {Rossini, Davide and Andolina, Gian Marcello and Polini, Marco},
  journal = {Phys. Rev. B},
  volume = {100},
  issue = {11},
  pages = {115142},
  numpages = {11},
  year = {2019},
  month = {Sep},
  publisher = {American Physical Society},
  doi = {10.1103/PhysRevB.100.115142},
  url = {https://link.aps.org/doi/10.1103/PhysRevB.100.115142}
}

@article{Alimuddin2019,
  title = {Bound on ergotropic gap for bipartite separable states},
  author = {Alimuddin, Mir and Guha, Tamal and Parashar, Preeti},
  journal = {Phys. Rev. A},
  volume = {99},
  issue = {5},
  pages = {052320},
  numpages = {17},
  year = {2019},
  month = {May},
  publisher = {American Physical Society},
  doi = {10.1103/PhysRevA.99.052320},
  url = {https://link.aps.org/doi/10.1103/PhysRevA.99.052320}
}

@article{Sen2021,
  title = {Local passivity and entanglement in shared quantum batteries},
  author = {Sen, Kornikar and Sen, Ujjwal},
  journal = {Phys. Rev. A},
  volume = {104},
  issue = {3},
  pages = {L030402},
  numpages = {6},
  year = {2021},
  month = {Sep},
  publisher = {American Physical Society},
  doi = {10.1103/PhysRevA.104.L030402},
  url = {https://link.aps.org/doi/10.1103/PhysRevA.104.L030402}
}

@article{Ahmadi2024,
  title = {Nonreciprocal Quantum Batteries},
  author = {Ahmadi, B. and Mazurek, P. and Horodecki, P. and Barzanjeh, S.},
  journal = {Phys. Rev. Lett.},
  volume = {132},
  issue = {21},
  pages = {210402},
  numpages = {7},
  year = {2024},
  month = {May},
  publisher = {American Physical Society},
  doi = {10.1103/PhysRevLett.132.210402},
  url = {https://link.aps.org/doi/10.1103/PhysRevLett.132.210402}
}

@article{Mitchison2021,
   author = {Mark T. Mitchison and John Goold and Javier Prior},
   doi = {10.22331/q-2021-07-13-500},
   issn = {2521-327X},
   journal = {Quantum},
   month = {7},
   pages = {500},
   title = {Charging a quantum battery with linear feedback control},
   volume = {5},
   year = {2021}
}

@article{Konar2024,
  title = {Multimode advantage in continuous-variable quantum batteries},
  author = {Konar, Tanoy Kanti and Patra, Ayan and Gupta, Rivu and Ghosh, Srijon and Sen(De), Aditi},
  journal = {Phys. Rev. A},
  volume = {110},
  issue = {2},
  pages = {022226},
  numpages = {13},
  year = {2024},
  month = {Aug},
  publisher = {American Physical Society},
  doi = {10.1103/PhysRevA.110.022226},
  url = {https://link.aps.org/doi/10.1103/PhysRevA.110.022226}
}

@article{Grazi2024,
  title = {Controlling Energy Storage Crossing Quantum Phase Transitions in an Integrable Spin Quantum Battery},
  author = {Grazi, Riccardo and Sacco Shaikh, Daniel and Sassetti, Maura and Traverso Ziani, Niccol{\'o} and Ferraro, Dario},
  journal = {Phys. Rev. Lett.},
  volume = {133},
  issue = {19},
  pages = {197001},
  numpages = {6},
  year = {2024},
  month = {Nov},
  publisher = {American Physical Society},
  doi = {10.1103/PhysRevLett.133.197001},
  url = {https://link.aps.org/doi/10.1103/PhysRevLett.133.197001}
}

@article{Formicola2025,
   author = {F. Formicola and G. Di Bello and G. De Filippis and V. Cataudella and D. Farina and C. A. Perroni},
   doi = {10.1103/2z1g-rgr9},
   issn = {2643-1564},
   issue = {4},
   journal = {Physical Review Research},
   month = {10},
   pages = {043086},
   title = {Local ergotropy dynamically witnesses many-body localized phases},
   volume = {7},
   year = {2025}
}

@article{Mitra2025,
   author = {Akash Mitra and Shashi C L Srivastava},
   doi = {10.1088/1367-2630/adf2d2},
   issn = {1367-2630},
   issue = {8},
   journal = {New Journal of Physics},
   month = {8},
   pages = {084601},
   title = {Bound energy, entanglement and identifying critical points in 1D long-range Kitaev model},
   volume = {27},
   year = {2025}
}

@misc{kerzner2026,
      title={Clifford Ergotropy -- determining the energetic cost of generating quantum magic}, 
      author={Noah Kerzner and Josey Stevens and Emery Doucet and Benjamin Vollmayr-Lee and Sebastian Deffner},
      year={2026},
      eprint={2611.35309},
      archivePrefix={arXiv},
      primaryClass={quant-ph},
      url={https://arxiv.org/abs/2611.35309}, 
}

@article{Bao2022,
  title = {Magic state distillation from entangled states},
  author = {Bao, Ning and Cao, ChunJun and Su, Vincent Paul},
  journal = {Phys. Rev. A},
  volume = {105},
  issue = {2},
  pages = {022602},
  numpages = {13},
  year = {2022},
  month = {Feb},
  publisher = {American Physical Society},
  doi = {10.1103/PhysRevA.105.022602},
  url = {https://link.aps.org/doi/10.1103/PhysRevA.105.022602}
}

@misc{maity2026,
      title={Clifford Ergotropy}, 
      author={Somnath Maity and Ryusuke Hamazaki},
      year={2026},
      eprint={2605.09878},
      archivePrefix={arXiv},
      primaryClass={quant-ph},
      url={https://arxiv.org/abs/2605.09878}, 
}

@article{Toth2005,
  title = {Entanglement detection in the stabilizer formalism},
  author = {T{\'o}th, G{\'e}za and G{\"u}hne, Otfried},
  journal = {Phys. Rev. A},
  volume = {72},
  issue = {2},
  pages = {022340},
  numpages = {14},
  year = {2005},
  month = {Aug},
  publisher = {American Physical Society},
  doi = {10.1103/PhysRevA.72.022340},
  url = {https://link.aps.org/doi/10.1103/PhysRevA.72.022340}
}

@article{Koenig2014,
   author = {Robert Koenig and John A. Smolin},
   doi = {10.1063/1.4903507},
   issn = {0022-2488},
   issue = {12},
   journal = {Journal of Mathematical Physics},
   month = {12},
   title = {How to efficiently select an arbitrary Clifford group element},
   volume = {55},
   year = {2014}
}

@article{Audenaert_2005,
doi = {10.1088/1367-2630/7/1/170},
url = {https://doi.org/10.1088/1367-2630/7/1/170},
year = {2005},
month = {aug},
publisher = {},
volume = {7},
number = {1},
pages = {170},
author = {Audenaert, Koenraad M R and Plenio, Martin B},
title = {Entanglement on mixed stabilizer states: normal forms and reduction procedures},
journal = {New Journal of Physics}
}

@article{Gross_2013,
   title={Stabilizer information inequalities from phase space distributions},
   volume={54},
   ISSN={1089-7658},
   url={http://dx.doi.org/10.1063/1.4818950},
   DOI={10.1063/1.4818950},
   number={8},
   journal={Journal of Mathematical Physics},
   publisher={AIP Publishing},
   author={Gross, David and Walter, Michael},
   year={2013},
   month=Aug }

@article{Bhatia2007,
   author = {Rajendra Bhatia},
   doi = {10.1007/BF02985689},
   issn = {0343-6993},
   issue = {3},
   journal = {The Mathematical Intelligencer},
   month = {6},
   pages = {41-46},
   title = {Spectral variation, normal matrices, and finsler geometry},
   volume = {29},
   year = {2007}
}

@misc{wennigerexpqdots,
      title={Experimental analysis of energy transfers between a quantum emitter and light fields}, 
      author={I. Maillette de Buy Wenniger and S. E. Thomas and M. Maffei and S. C. Wein and M. Pont and N. Belabas and S. Prasad and A. Harouri and A. Lemaître and I. Sagnes and N. Somaschi and A. Auffèves and P. Senellart},
      year={2023},
      eprint={2202.01109},
      archivePrefix={arXiv},
      primaryClass={quant-ph},
      url={https://arxiv.org/abs/2202.01109}, 
}

@article{Quach2022,
   author = {James Q. Quach and Kirsty E. McGhee and Lucia Ganzer and Dominic M. Rouse and Brendon W. Lovett and Erik M. Gauger and Jonathan Keeling and Giulio Cerullo and David G. Lidzey and Tersilla Virgili},
   doi = {10.1126/sciadv.abk3160},
   issn = {2375-2548},
   issue = {2},
   journal = {Science Advances},
   month = {1},
   title = {Superabsorption in an organic microcavity: Toward a quantum battery},
   volume = {8},
   year = {2022}
}

@article{Joshi2022,
  title = {Experimental investigation of a quantum battery using star-topology NMR spin systems},
  author = {Joshi, Jitendra and Mahesh, T. S.},
  journal = {Phys. Rev. A},
  volume = {106},
  issue = {4},
  pages = {042601},
  numpages = {8},
  year = {2022},
  month = {Oct},
  publisher = {American Physical Society},
  doi = {10.1103/PhysRevA.106.042601},
  url = {https://link.aps.org/doi/10.1103/PhysRevA.106.042601}
}

@article{superconducting_battrey_1,
  title = {Superconducting transmon qubit-resonator quantum battery},
  author = {Dou, Fu-Quan and Yang, Fang-Mei},
  journal = {Phys. Rev. A},
  volume = {107},
  issue = {2},
  pages = {023725},
  numpages = {10},
  year = {2023},
  month = {Feb},
  publisher = {American Physical Society},
  doi = {10.1103/PhysRevA.107.023725},
  url = {https://link.aps.org/doi/10.1103/PhysRevA.107.023725}
}

@article{superconducting_battrey_2,
  title = {Resonator-qutrit quantum battery},
  author = {Yang, Fang-Mei and Dou, Fu-Quan},
  journal = {Phys. Rev. A},
  volume = {109},
  issue = {6},
  pages = {062432},
  numpages = {9},
  year = {2024},
  month = {Jun},
  publisher = {American Physical Society},
  doi = {10.1103/PhysRevA.109.062432},
  url = {https://link.aps.org/doi/10.1103/PhysRevA.109.062432}
}

@article{AI_quantum_battery,
  title = {Artificial intelligence discovery of a charging protocol in a micromaser quantum battery},
  author = {Rodr\'{\i}guez, Carla and Rosa, Dario and Olle, Jan},
  journal = {Phys. Rev. A},
  volume = {108},
  issue = {4},
  pages = {042618},
  numpages = {10},
  year = {2023},
  month = {Oct},
  publisher = {American Physical Society},
  doi = {10.1103/PhysRevA.108.042618},
  url = {https://link.aps.org/doi/10.1103/PhysRevA.108.042618}
}

@article{Aaronson2004,
  title = {Improved simulation of stabilizer circuits},
  author = {Aaronson, Scott and Gottesman, Daniel},
  journal = {Phys. Rev. A},
  volume = {70},
  issue = {5},
  pages = {052328},
  numpages = {14},
  year = {2004},
  month = {Nov},
  publisher = {American Physical Society},
  doi = {10.1103/PhysRevA.70.052328},
  url = {https://link.aps.org/doi/10.1103/PhysRevA.70.052328}
}

@misc{Michael2026,
      title={Basis-independent stabilizerness and maximally noisy magic states}, 
      author={Michael Zurel and Jack Davis},
      year={2026},
      eprint={2602.22336},
      archivePrefix={arXiv},
      primaryClass={quant-ph},
      url={https://arxiv.org/abs/2602.22336}, 
}

@misc{Ayan2024,
      title={Qubit magic-breaking channels}, 
      author={Ayan Patra and Rivu Gupta and Alessandro Ferraro and Aditi Sen De},
      year={2024},
      eprint={2409.04425},
      archivePrefix={arXiv},
      primaryClass={quant-ph},
      url={https://arxiv.org/abs/2409.04425}, 
}

@Article{Su2021,
AUTHOR = {Su, Zhaofeng},
TITLE = {Local Information as an Essential Factor for Quantum Entanglement},
JOURNAL = {Entropy},
VOLUME = {23},
YEAR = {2021},
NUMBER = {6},
ARTICLE-NUMBER = {728},
URL = {https://www.mdpi.com/1099-4300/23/6/728},
PubMedID = {34201184},
ISSN = {1099-4300},
DOI = {10.3390/e23060728}
}

@article{Gong2022,
   author = {Ming Gong and Xiao Yuan and Shiyu Wang and Yulin Wu and Youwei Zhao and Chen Zha and Shaowei Li and Zhen Zhang and Qi Zhao and Yunchao Liu and Futian Liang and Jin Lin and Yu Xu and Hui Deng and Hao Rong and He Lu and Simon C Benjamin and Cheng-Zhi Peng and Xiongfeng Ma and Yu-Ao Chen and Xiaobo Zhu and Jian-Wei Pan},
   doi = {10.1093/nsr/nwab011},
   issn = {2095-5138},
   issue = {1},
   journal = {National Science Review},
   month = {1},
   title = {Experimental exploration of five-qubit quantum error-correcting code with superconducting qubits},
   volume = {9},
   year = {2022}
}

@article{Laflamme1996,
  title = {Perfect Quantum Error Correcting Code},
  author = {Laflamme, Raymond and Miquel, Cesar and Paz, Juan Pablo and Zurek, Wojciech Hubert},
  journal = {Phys. Rev. Lett.},
  volume = {77},
  issue = {1},
  pages = {198--201},
  numpages = {0},
  year = {1996},
  month = {Jul},
  publisher = {American Physical Society},
  doi = {10.1103/PhysRevLett.77.198},
  url = {https://link.aps.org/doi/10.1103/PhysRevLett.77.198}
}

@article{HORODECKI199621,
title = {Teleportation, Bell's inequalities and inseparability},
journal = {Physics Letters A},
volume = {222},
number = {1},
pages = {21-25},
year = {1996},
issn = {0375-9601},
doi = {https://doi.org/10.1016/0375-9601(96)00639-1},
url = {https://www.sciencedirect.com/science/article/pii/0375960196006391},
author = {Ryszard Horodecki and Michał Horodecki and Paweł Horodecki}
}

@article{HORODECKI1995340,
title = {Violating Bell inequality by mixed spin-12 states: necessary and sufficient condition},
journal = {Physics Letters A},
volume = {200},
number = {5},
pages = {340-344},
year = {1995},
issn = {0375-9601},
doi = {https://doi.org/10.1016/0375-9601(95)00214-N},
url = {https://www.sciencedirect.com/science/article/pii/037596019500214N},
author = {R. Horodecki and P. Horodecki and M. Horodecki}
}

@article{sun2025,
   author = {Jiace Sun and Lixue Cheng and Shi-Xin Zhang},
   doi = {10.22331/q-2025-06-24-1782},
   issn = {2521-327X},
   journal = {Quantum},
   month = {6},
   pages = {1782},
   title = {Stabilizer ground states for simulating quantum many-body physics: theory, algorithms, and applications},
   volume = {9},
   year = {2025}
}

@article{Yang2023,
  title = {Battery Capacity of Energy-Storing Quantum Systems},
  author = {Yang, Xue and Yang, Yan-Han and Alimuddin, Mir and Salvia, Raffaele and Fei, Shao-Ming and Zhao, Li-Ming and Nimmrichter, Stefan and Luo, Ming-Xing},
  journal = {Phys. Rev. Lett.},
  volume = {131},
  issue = {3},
  pages = {030402},
  numpages = {7},
  year = {2023},
  month = {Jul},
  publisher = {American Physical Society},
  doi = {10.1103/PhysRevLett.131.030402},
  url = {https://link.aps.org/doi/10.1103/PhysRevLett.131.030402}
}

@article{Salvia2021,
  doi = {10.22331/q-2021-08-03-514},
  url = {https://doi.org/10.22331/q-2021-08-03-514},
  title = { On the distribution of the mean energy in the unitary orbit of quantum states},
  author = {Salvia, Raffaele and Giovannetti, Vittorio},
  journal = {{Quantum}},
  issn = {2521-327X},
  publisher = {{Verein zur F{\"{o}}rderung des Open Access Publizierens in den Quantenwissenschaften}},
  volume = {5},
  pages = {514},
  month = aug,
  year = {2021}
}

@article{horodecki96,
title = {Teleportation, Bell's inequalities and inseparability},
journal = {Physics Letters A},
volume = {222},
number = {1},
pages = {21-25},
year = {1996},
issn = {0375-9601},
doi = {https://doi.org/10.1016/0375-9601(96)00639-1},
url = {https://www.sciencedirect.com/science/article/pii/0375960196006391},
author = {Ryszard Horodecki and Michał Horodecki and Paweł Horodecki}
}

@book{Nielsen2000,
  title={Quantum Computation and Quantum Information},
  author={Michael A. Nielsen and Isaac L. Chuang},
  publisher={Cambridge University Press},
  year={2000},
  address={Cambridge, UK},
  isbn={978-0-521-63503-5}
}

@article{Howard2017,
  title = {Application of a Resource Theory for Magic States to Fault-Tolerant Quantum Computing},
  author = {Howard, Mark and Campbell, Earl},
  journal = {Phys. Rev. Lett.},
  volume = {118},
  issue = {9},
  pages = {090501},
  numpages = {6},
  year = {2017},
  month = {Mar},
  publisher = {American Physical Society},
  doi = {10.1103/PhysRevLett.118.090501},
  url = {https://link.aps.org/doi/10.1103/PhysRevLett.118.090501}
}

@article{Hamaguchi2024,
  doi = {10.22331/q-2024-09-05-1461},
  url = {https://doi.org/10.22331/q-2024-09-05-1461},
  title = {Handbook for {Q}uantifying {R}obustness of {M}agic},
  author = {Hamaguchi, Hiroki and Hamada, Kou and Yoshioka, Nobuyuki},
  journal = {{Quantum}},
  issn = {2521-327X},
  publisher = {{Verein zur F{\"{o}}rderung des Open Access Publizierens in den Quantenwissenschaften}},
  volume = {8},
  pages = {1461},
  month = sep,
  year = {2024}
}

@article{werner1989,
  title = {Quantum states with Einstein-Podolsky-Rosen correlations admitting a hidden-variable model},
  author = {Werner, Reinhard F.},
  journal = {Phys. Rev. A},
  volume = {40},
  issue = {8},
  pages = {4277--4281},
  numpages = {0},
  year = {1989},
  month = {Oct},
  publisher = {American Physical Society},
  doi = {10.1103/PhysRevA.40.4277},
  url = {https://link.aps.org/doi/10.1103/PhysRevA.40.4277}
}

@misc{gottesman1997,
      title={Stabilizer Codes and Quantum Error Correction}, 
      author={Daniel Gottesman},
      year={1997},
      eprint={quant-ph/9705052},
      archivePrefix={arXiv},
      primaryClass={quant-ph},
      url={https://arxiv.org/abs/quant-ph/9705052}, 
}

@article{Grassl1997,
  title = {Codes for the quantum erasure channel},
  author = {Grassl, M. and Beth, Th. and Pellizzari, T.},
  journal = {Phys. Rev. A},
  volume = {56},
  issue = {1},
  pages = {33--38},
  numpages = {0},
  year = {1997},
  month = {Jul},
  publisher = {American Physical Society},
  doi = {10.1103/PhysRevA.56.33},
  url = {https://link.aps.org/doi/10.1103/PhysRevA.56.33}
}

@article{Devitt2013,
doi = {10.1088/0034-4885/76/7/076001},
url = {https://doi.org/10.1088/0034-4885/76/7/076001},
year = {2013},
month = {jun},
publisher = {IOP Publishing},
volume = {76},
number = {7},
pages = {076001},
author = {Devitt, Simon J and Munro, William J and Nemoto, Kae},
title = {Quantum error correction for beginners},
journal = {Reports on Progress in Physics}
}

@article{Roffe2019,
  title = {Quantum error correction: an introductory guide},
  volume = {60},
  ISSN = {1366-5812},
  url = {http://dx.doi.org/10.1080/00107514.2019.1667078},
  DOI = {10.1080/00107514.2019.1667078},
  number = {3},
  journal = {Contemporary Physics},
  publisher = {Informa UK Limited},
  author = {Roffe,  Joschka},
  year = {2019},
  month = {July},
  pages = {226–245}
}

@article{terhal_rmp_2015,
  title = {Quantum error correction for quantum memories},
  author = {Terhal, Barbara M.},
  journal = {Rev. Mod. Phys.},
  volume = {87},
  issue = {2},
  pages = {307--346},
  numpages = {40},
  year = {2015},
  month = {Apr},
  publisher = {American Physical Society},
  doi = {10.1103/RevModPhys.87.307},
  url = {https://link.aps.org/doi/10.1103/RevModPhys.87.307}
}

@misc{gottesman2005,
      title={Quantum Error Correction and Fault-Tolerance}, 
      author={Daniel Gottesman},
      year={2005},
      eprint={quant-ph/0507174},
      archivePrefix={arXiv},
      primaryClass={quant-ph},
      url={https://arxiv.org/abs/quant-ph/0507174}, 
}

@article{Wagner2022,
  doi = {10.22331/q-2022-09-19-809},
  url = {https://doi.org/10.22331/q-2022-09-19-809},
  title = {Pauli channels can be estimated from syndrome measurements in quantum error correction},
  author = {Wagner, Thomas and Kampermann, Hermann and Bru{\ss{}}, Dagmar and Kliesch, Martin},
  journal = {{Quantum}},
  issn = {2521-327X},
  publisher = {{Verein zur F{\"{o}}rderung des Open Access Publizierens in den Quantenwissenschaften}},
  volume = {6},
  pages = {809},
  month = {sep},
  year = {2022}
}

@article{Preskill2018,
  doi = {10.22331/q-2018-08-06-79},
  url = {https://doi.org/10.22331/q-2018-08-06-79},
  title = {Quantum Computing in the {NISQ} era and beyond},
  author = {Preskill, John},
  journal = {Quantum},
  issn = {2521-327X},
  publisher = {{Verein zur F{\"{o}}rderung des Open Access Publizierens in den Quantenwissenschaften}},
  volume = {2},
  pages = {79},
  month = {aug},
  year = {2018}
}
\onecolumngrid
\appendix
\section{Proof of Proposition~\ref{pro:GCE_AE_C}}
\label{app:prop1}

Here, we derive the expression for global Clifford ergotropy and then use the same construction to obtain the global Clifford anti-ergotropy and capacity. For the Hamiltonian, \(H^\xi\) given in Eq.~(\ref{eq:Hamiltonian}), the global Clifford ergotropy defined in Eq.~(\ref{eq:global_ergo}),  can be expressed as
\begin{eqnarray}
\mathcal W_{\mathcal C}^G(\rho_{_N},H)
=Tr(\rho_{_N} H) -
\min_{U\in\mathcal{C}} \sum_{i=1}^{N}
\Tr\big(\rho_{_N} U^\dagger \sigma_i^\xi U \big),
\label{eq:new_global_ergotropy}
\end{eqnarray}

Under the action of a Clifford unitary, each Pauli operator in the Hamiltonian is mapped to another Pauli string up to a sign, i.e.,
\begin{eqnarray}
U^{\dagger} \sigma_{i}^\xi U = s_{i} P_i,~ s_i\in\{+ 1,-1\}, ~ P_i \in \mathcal{P}_N, ~i =1,2,\ldots,N.\nonumber\\
\label{eq:convert}
\end{eqnarray}
The Pauli strings \(P_i\) are not arbitrary, since they are obtained by applying the same Clifford unitary to all the local Pauli operators. In the original Hamiltonian, the operators \(\sigma^\xi\) are distinct, non identity operators and commute with each other. Since, unitary conjugation preserves these properties, the resulting Pauli string satisfy \(P_i\neq P_j\) for \(i\neq j\), \(P_i\neq I^{\otimes N}\) and \([P_i,P_j]=0,~\forall i,j\). Moreover, the local Pauli operators \(\sigma_i^\xi\) act on different qubits and are independent. To see how the property is preserved, we multiply the corresponding relation in Eq.~\eqref{eq:convert} for any nonzero binary vector \(a=\{a_1,a_2,\ldots,a_N\}\in \{0,1\}^N\). This gives,
\begin{eqnarray}
U^\dagger \big(\prod_{i=1}^N(\sigma^\xi_i)^{a_i} \big)U&=&\big(\prod_{i=1}^Ns_i^{a_i}\big)\prod_{i=1}^NP_i^{a_i}.
    \label{eq:identity_condition}
\end{eqnarray}
Since \(a\neq 0\), the product on the left before conjugation acts non trivially on at least one qubit and is not proportional to the identity. The same holds after unitary conjugation. As \(\prod_{i=1}^Ns_i^{a_i}=\pm 1\), we obtain \(\prod P_i^{a_i}\neq I^{\otimes N}\) for every nonzero \(a\). Hence, the transformed Pauli strings remain independent. Substituting Eq.~\eqref{eq:convert} into the second term of Eq.~\eqref{eq:new_global_ergotropy}, we obtain the minimum energy as
\begin{eqnarray}
E_{\mathrm{min}}&=&\min_{U\in \mathcal{C}}\sum_{i=1}^Ns_i\Tr(\rho_{_N}P_i),
    \label{eq:min_eng}
\end{eqnarray}
where the signs and Pauli strings on the right are those obtained from \(U\) through Eq.~\eqref{eq:convert}. To express the minimization in terms of Pauli strings alone, we use the set of admissible Pauli tuples given in Definition \ref{def:tuples_pauli}. We have shown that every Clifford unitary is an element of \(\mathcal{M}_N\). Conversely, every element of \(\mathcal{M}_N\) can be obtained through Clifford conjugation. Indeed, up to phases, the Pauli strings have a binary symplectic representation. In this representation, the symplectic product determines whether two Pauli strings commute. The independent commuting strings \(P_1,\ldots,P_N\) form a basis of a maximal commuting (isotropic) space, which can be extended to a symplectic basis. The same is true for local operators \(\sigma_1^\xi,\ldots,\sigma_N^\xi\). A symplectic transformation maps one basis to the other, and every such transformation is implemented by a Clifford unitary. Thus, there exists a Clifford unitary \(U_0\) satisfying Eq.~\eqref{eq:convert} for the chosen tuples, with some initial signs.

These signs can also be changed independently. For each qubit, one may choose a single-qubit Pauli operator that anti-commutes with \(\sigma_i^\xi\) and commutes with all \(\sigma_j^\xi\) for \(j\neq i\). Multiplying \(U_0\) on the left by products of such Pauli operators changes any desired subset of signs without changing the unsigned strings \(P_i\). Therefore, every admissible tuple is accessible with every choice of signs.

We now level the elements of \(\mathcal{M}_N\) by \(g_N^{(m)}=(P_1^{(m)},\ldots, P_N^{(m)})\), where \(m=1,\ldots,|\mathcal{M}_N|\). Using the above result Eq.~\eqref{eq:min_eng} becomes
\begin{eqnarray}
E_{\min}&=&\min_{\substack{g^{(m)}\in\mathcal{M}_N\\ s_1,\ldots,s_N\in\{\pm1\}}}\ \sum_{i=1}^{N}s_i\,\Tr\big(\rho_{_N}P_i^{(m)}\big).
\label{eq:min_erg_tup}
\end{eqnarray}
For a fixed admissible tuple, the expectation value of each Pauli string is real. Since the sign \(s_i\) can be chosen independently, the minimum of each term is attained by choosing \(s_i=\mathrm{sgn}\Tr\big(\rho_{_N}P_i^{(m)}\big)\) whenever the expectation value is non-zero. If it is zero, either sign can be chosen. Therefore, Eq.~\eqref{eq:min_erg_tup} reduces to 
\begin{eqnarray}
E_{\min}&=&-\max_{g_N^{(m)}\in \mathcal{M}_N}\sum_{i=1}^N|\Tr(\rho_{_N}P_i^{(m)})|.
    \label{eq:min_ergo_sim}
\end{eqnarray}
Substituting Eq.~\eqref{eq:min_ergo_sim} into Eq.~\eqref{eq:new_global_ergotropy}, and using the definition of \(F_G(\rho_{_N})\) in Eq.~\eqref{eq:FG}, we obtain the expression of global Clifford unitary given in Eq.~\eqref{eq:WG_closed}. Therefore, having obtained the global Clifford ergotropy, we now evaluate the global Clifford anti-ergotropy.
\begin{eqnarray}
\mathcal{W}_{\mathcal{C}}^{\mathrm{anti},G}(\rho_{_N},H^{\xi})&=&\Tr(\rho_{_N}H^{\xi})-\max_{U\in\mathcal{C}}\sum_{i=1}^{N}\Tr\big(\rho_{_N}U^\dagger\sigma_i^{\xi}U\big).
\label{eq:anti_app}
\end{eqnarray}
The restrictions on the Pauli strings under Clifford conjugation do not depend on whether the energy is minimized or maximized. Hence, using the same admissible tuples and independent signs as before, the maximum energy can be expressed as
\begin{eqnarray}
E_{\max}&=&\max_{\substack{g^{(m)}_N\in\mathcal{M}_N\\ s_1,\ldots,s_N\in\{\pm1\}}}\ \sum_{i=1}^{N}s_i\,\Tr\big(\rho_{_N}P_i^{(m)}\big).
\label{eq:Emax_signs}
\end{eqnarray}
Unlike the minimization in Eq.~\eqref{eq:min_erg_tup}, here we choose $s_i=\operatorname{sgn}\big[\Tr(\rho_{_N}P_i^{(m)})\big]$ for each nonzero expectation value. Consequently, every term in the sum becomes nonnegative, and Eq.~\eqref{eq:Emax_signs} reduces to
\begin{eqnarray}
E_{\max}&=&\max_{g^{(m)}_N\in\mathcal{M}_N}\ \sum_{i=1}^{N}\big|\Tr\big(\rho_{_N}P_i^{(m)}\big)\big|.
\label{eq:Emax_abs}
\end{eqnarray}
Substituting this expression into Eq.~\eqref{eq:anti_app}, we obtain the global Clifford anti-ergotropy given in Eq.~\eqref{eq:Wanti_closed}. Finally, the global Clifford ergotropic capacity is the difference between the global Clifford ergotropy and anti-ergotropy. Subtracting Eq.~\eqref{eq:Wanti_closed} from Eq.~\eqref{eq:WG_closed}, the common term $\Tr(\rho_{_N}H^{\xi})$ cancels, leaving
\begin{eqnarray}
C_{\mathcal{C}}^{G}(\rho_{_N},H^{\xi})&=&2\max_{g^{(m)}_N\in\mathcal{M}_N}\ \sum_{i=1}^{N}\big|\Tr\big(\rho_{_N}P_i^{(m)}\big)\big|=2F_G(\rho_{_N}).
\label{eq:cap_app}
\end{eqnarray}
This is the expression given in Eq.~\eqref{eq:CG_closed} and completes the proof.

\section{Proof of Proposition~\ref{pro:kloc_ergo}}
\label{app:kloc_ergo}

We now derive the \(k\)-local ergotropy for a division of the \(N\)-qubit system into \(k\)-partitions, \(\mathcal{A}_1|\mathcal{A}_2|\ldots,|\mathcal{A}_k\), where the partition \(\mathcal{A}_i\) contains \(N_i\) qubits and \(\sum_{i=1}^kN_i=N\). Since the Hamiltonian in Eq.~\eqref{eq:k_local_def} contains only local Pauli operators, it can be written as 
\begin{eqnarray}
H=\sum_{i=1}^k H_{\mathcal{A}_i}\otimes I_{\bar{\mathcal{A}}_i},
\end{eqnarray}
where \(\bar{\mathcal{A}}_i\) represent  the collection of all partitions except \(\mathcal{A}_i\) and \(I_{\bar{\mathcal{A}}_i}\)
is the identity operator on these qubits. The Hamiltonian of a partition \(\mathcal{A}_i\) is given by
\begin{eqnarray}
    H_{\mathcal{A}_i}=\sum_{j \in \mathcal{A}_i}^{N_i} \sigma^\xi_j.
    \label{eq:ham_part_A_i}
\end{eqnarray}
where \(j\) labels the qubit within the partition \(\mathcal{A}_i\). In Eq.~\eqref{eq:k_local_def}, the allowed operation are restricted to \(U_k=\bigotimes_{i=1}^kU_{\mathcal{A}_i}\), where \(U_{\mathcal{A}_i}\in \mathcal{C}_{\mathcal{A}_i}\) is a Clifford unitary acting on partition \(\mathcal{A}_i\). Under the action of this unitary, the Hamiltonian in the Heisenberg picture transforms as 

\begin{eqnarray}
H'
&=&\bigg(\overset{k}{\underset{i=1}{\otimes}} U^\dagger_{\mathcal{A}_i}\bigg)
\bigg(\sum_{i=1}^k H_{\mathcal{A}_i}\otimes I_{\bar{\mathcal{A}}_i}\bigg)
\bigg(\overset{k}{\underset{i=1}{\otimes}} U_{\mathcal{A}_i}\bigg) \nonumber\\
&=& \sum_{i=1}^k \big(U^\dagger_{\mathcal{A}_i}H_{\mathcal{A}_i}U_{\mathcal{A}_i} \otimes I_{\bar{\mathcal{A}}_i} \big)\nonumber\\
&=& \sum_{i=1}^k(H_{\mathcal{A}_i}'\otimes I_{\bar{\mathcal{A}}_i})
\label{eq:H_prime}
\end{eqnarray}
where \(H_{\mathcal{A}_i}' =U^\dagger_{\mathcal{A}_i}H_{\mathcal{A}_i}U_{\mathcal{A}_i} \). Since the transformed Hamiltonian remains a sum of local terms, its expectation values depends only on the reduced states \(\rho_{\mathcal{A}_i}=\Tr_{\bar{\mathcal{A}_i}}(\rho_{_N})\). Thus, using Eqs.~\eqref{eq:ham_part_A_i} and Eq.~\eqref{eq:H_prime}, the final energy is given by 
\begin{eqnarray}
E_{\mathrm{final}}
&=&\Tr(\rho_{_N} H') \nonumber\\
&=&\sum_{i=1}^k\big[\Tr(\rho_{\mathcal{A}_i} H'_{\mathcal{A}_i})\big]\nonumber\\
&=& \sum_{i=1}^{k} \sum_{j=1}^{N_i} \Tr[\rho_{\mathcal{A}_i} U_{\mathcal{A}_i}^\dagger \sigma_i^\xi U_{\mathcal{A}_i}] .
\label{eq:E_final}
\end{eqnarray}
The initial energy is similarly given by \(\Tr(\rho_{_N}H^\xi)=\sum_{i=1}^k\Tr(\rho_{\mathcal{A}_i} H_{\mathcal{A}_i})\). Moreover, since the Clifford unitary on each partition can be chosen independently, the minimization of the total final energy separates into \(k\)-independent minimization. Therefore, using Eq.~(\ref{eq:k_local_def}), the \(k-\) local ergotropy can be written as
\begin{eqnarray}
    \mathcal W_{\mathcal C}^{k-\text{loc}}(\rho_{_N},H) &=& \sum_{i=1}^k\bigg[\Tr[\rho_{\mathcal{A}_i} H_{\mathcal{A}_i}]\nonumber\\&-& \underset{U_{\mathcal{A}_i} \in \mathcal{C}_{\mathcal{A}_i}}{\min} \sum_{j=1}^{N_i} \Tr[\rho_{\mathcal{A}_i} U_{\mathcal{A}_i}^\dagger \sigma_i^\xi U_{\mathcal{A}_i}]\bigg]\nonumber\\
    \label{eq:k_local_er_n}
\end{eqnarray}
Each term of Eq.~\eqref{eq:k_local_er_n} is the global Clifford ergotropy of \(\rho_{\mathcal{A}_i}\). Applying the result obtained in Appendix~\ref{app:prop1} to each partition, we obtain 
\begin{eqnarray}
    \mathcal{W}_{\mathcal{C}}^{k-loc}(\rho_{_N},H^{\xi})&=&\sum_{i=1}^k\bigg[\Tr(\rho_{\mathcal{A}_i}H_{\mathcal{A}_i})+\max_{g_{\mathcal{A}_i}^{(m)}\in\mathcal{M}_{N_i}}\sum_{j=1}^{N_i}|\Tr(\rho_{\mathcal{A}_i}P_{j,\mathcal{A}_i}^{(m)})|\bigg],\nonumber\\&=&\sum_{i=1}^k\big[\Tr(\rho_{\mathcal{A}_i}H_{\mathcal{A}_i})+F_{\mathcal{A}_i}(\rho_{\mathcal{A}_i})\big]
    \label{eq:kloc_new_sim}
\end{eqnarray}
where \(g_{\mathcal{A}_i}^{(m)}=P_{1,\mathcal{A}_i}^{(m)},\ldots,P_{N,\mathcal{A}_i}^{(m)}\in \mathcal{M}_{N_i}\) and \(F_{\mathcal{A}_i}(\rho_{\mathcal{A}_i})\) is defined in Eq.~\eqref{eq:FA_i}. This produces Eq.~\eqref{eq:kloc_sim} and completes the proof. 

\section{Commutation relation between generators for the Case~\ref{case:2d}}
\label{app:reduce_gen}
Here we show that the generators of \(\mathcal{S}=\langle s_1,\ldots,s_r\rangle\) can always be chosen so that only one generator anti-commutes with \(E_i\) alone, and the other generator anti-commutes with \(E_j\) alone, while the remaining \(r-2\) commutes with both error operator in the Case \(4\). Using commutation relations, we first arrange the generators into four set 
\begin{eqnarray}
    [s_k,E_i]&=&0, ~[s_k,E_j]=0,~~~~\text{for}~ 1\le k \le l, \nonumber\\
   {} [s_k,E_i]&=&0,~\{x_k,E_j\} =0,~~\text{for}~ l<k\le l+m,\nonumber\\
   {}\{s_k,E_i\}&=&0,~[s_k,E_j]=0,~~~~\text{for}~ l+m<k\le l+m+n,\nonumber\\
   \{s_k,E_i\}&=&0,~\{s_k,E_j\} = 0,~~~\text{for}~l+m+n <k\le r,
\end{eqnarray}
with \(l+m+n+p=r\). Now we rearrange the generators as
\begin{eqnarray}
   && \tilde{s}_{l+1} = s_{l+1}, \quad \tilde{s}_k = s_{l+1} s_k, \quad l+1<k\le l+m\nonumber\\
   && \tilde{s}_{l+m+1} = s_{l+m+1},\quad \tilde{s}_k = s_{l+m+1}s_{k},\quad l+m+1< k\le l+m+n\nonumber\\
    && \tilde{s}_{l+m+n+1}=s_{l+m+n+1},\quad \tilde{s}_{k} = s_{l+m+n+1}s_{k},\quad l+m+n+1< k\le r.
\end{eqnarray}
After this rearranging, the generator \(\tilde{s}_{l+1}\) commutes with \(E_i\) and anti-commutes with \(E_j\), the genrator \(\tilde{s}_{l+m+1}\) anticommute with \(E_i\) and commutes with, \(E_j\) and the generator \(\tilde{s}_{l+m+n+1}\) anti-commutes with both errors, while the other \(r-3\) generator commutes with both the errors. Again, we rearrange the generator as \( \tilde{s}'_{l+m+n+1} =\tilde{s}_{l+m+n+1}\tilde{s}_{l+1}\). After this rearrangement \(\tilde{s}_{l+m+n+1}'\) anti-commutes with \(X_i\) and commutes with \(E_j\). Consequently, \(\tilde{s}_{l+1}\) and \(\tilde{s}_{l+m+n+1}'\) commutes with \(E_i\) and anti-commutes with \(E_j\) and \(\tilde{s}_{l+m+1}\) anti-commutes with \(E_i\) and commutes with \(E_j\). Furthermore, we again rerange the generator as \(\tilde{s}''_{l+m+n+1}=\tilde{s}'_{l+m+n+1}\tilde{s}_{l+m+1}\), which is commute with both the error operators. Thus, the total \(r-2\) number of generator commutes with both the error, while one generator commute with \(E_i\) alone, one generator commutes with \(E_j\) alone.

\section{Locating errors via CEG: Single-qubit case}
\label{app:CEG1error}
Here, we apply the three steps of Sec. \ref{sec:protocol_error} when a Pauli error \(E_j\in\{X_j,Y_j,Z_j\}\) acts with probability \(p\) on one unknown qubit \(j\). We consider same stabilizer code state \(\rho_N^S\) of rank \(r\) as in Sec.~\ref{subsec:CEG2noise}, and the noisy state is \(\tilde{\rho}_N^S=\mathcal{E}_j(\rho_N^S)\) with \(\mathcal{E}_j\) given in Eq.~(\ref{eq:each_error_channel}). Each element \(g\in\mathcal{S}\) either commutes or anti-commutes with \(E_j\). Therefore, we derive \(\mathcal{S}\) into two sets,

\begin{eqnarray}
    \mathcal{S}_+ =\{ g\in \mathcal{S} \big| gE_j = E_jg\}, \, ~~\text{and}
    ~~~~ \mathcal{S}_- =\{ g\in \mathcal{S} \big| gE_j =- E_jg\},
    \label{eq:subset_global}
\end{eqnarray}
such that \(\mathcal{S}_+\cup\mathcal{S}_-=\mathcal{S}\). Therefore, after the noise the state looks like 
\begin{eqnarray}
    \tilde{\rho}_{_N}^{\mathcal{S}} = \frac{1}{2^N}\big[  \sum_{g\in \mathcal{S}_+}  g + (1-2p) \sum_{g\in \mathcal{S}_-} g  \big].
    \label{eq:noisy_state}
\end{eqnarray}
There are two possible cases.

\begin{caselist}
    \item\label{case:1a} {\it The error operator commutes.} If  all the generators \(s_i\) (\(i=1,2,\ldots,r\))  commute with \(E_j\), i.e., \([s_i,E_j]=0\) \(\forall\) \(i = 1, 2, \ldots, r\),   \([g,E_j]=0~ \forall g\in\mathcal{S}\), because of every element \(g\in\mathcal{S}\) is a product of the generators. Consequently, \(\mathcal{S}_+=\mathcal{S}\) with \(\mathrm{rank}(\mathcal{S}_+)=\mathrm{rank}(\mathcal{S})=r\) and the other set, \(\mathcal{S}_-=\mathbf{\Phi}\), which is a null set. Therefore, in this case,  the state is  \(\tilde{\rho}_{_N}^{\mathcal{S}} = \rho_{_N}^{\mathcal{S}}.\)

\item\label{case:1b} {\it The error operator anti-commutes with some generators.} In this case, some of the generators anticommute with $E_j$. Let \(l\) generators that anti-commute with \(E_j\) and the other \((r-l)\) generators commute with \(E_j\), i.e.,
\begin{eqnarray}
    \{E_j,s_i\} &=& 0,~~i=1,2,\ldots,l, \, \text{and} \nonumber\\
  ~ [E_j,s_i] &=& 0,~~ i=l+1,l+2,\ldots,r.
\end{eqnarray}
The generators of a stabilizer group are not unique, so we choose a new generator set \cite{Nielsen2000}, defined as  
\begin{eqnarray}
   && \tilde{s}_1=s_1,~~ \tilde{s}_i = s_1 s_i \;\; (i=2,3,\ldots,l), \, \text{and} \nonumber\\
   && \tilde{s}_i = s_i \;\; (i=l+1,l+2,\ldots,r).
\end{eqnarray}
Every $\tilde{s}_i$ is a product of elements of $\mathcal{S}$, and the original generators can be recovered as $s_i=\tilde{s}_1\tilde{s}_i$ for $2\le i\le l$. Therefore, $\tilde{\mathcal{S}}=\langle\tilde{s}_1,\tilde{s}_2,\ldots,\tilde{s}_r\rangle$ is the same group as $\mathcal{S}$, and the state does not change due to this rearrangement.
 In the new generator set, \(E_j \tilde{s}_1=-\tilde{s}_1E_j\), and \(E_j\tilde{s}_i=\tilde{s}_iE_j\) for \(i=2,\ldots, r\). Thus, only one generator anti-commutes with $E_j$ and the other $r-1$ generators commute with it. Hence, the rank of the subgroup $\mathcal{S}_+$ is $r-1$.
Therefore, in this case, the state is as in Eq.~(\ref{eq:noisy_state}).
\end{caselist}

With this two case we now go through the steps of the protocol.

{\it Step \ref{protocol:detection}. \textbf{Compute GCEC}.} Since Cases \ref{case:1a} and \ref{case:1b} have the same form as Cases \ref{case:2a} and \ref{case:2b}, therefore $F_G(\tilde{{\rho}}_N^S)=r$ in Case \ref{case:1a} and $F_G(\tilde{{\rho}}_N^S)=r-1+q$ in Case \ref{case:1b}, with \(q=|1-2p|\). For Case \ref{case:1a} state does not change, so the GCEC same as noise less case, while GCEC decreases by \(2(1-q)\) in Case \ref{case:1b}, where Step~\ref{protocol:detection} detects the noise. However, the decrease is the same for every \(j\), so this step does not tell us which qubit is noisy.

{\it Step \ref{protocol:single_check}. \textbf{Compute the capacity of each qubit}.} For \(k\neq j\), no error acts on qubit \(k\), therefore the reduce state, \(\tilde{\rho}_k\) and its capacity \(2r_k\) do not change due to the noise. Now for the noisy qubit, there are two possibility as follows:

First, if \(r_j=0\), qubit \(j\) is maximaly mixed and its capacity is zero with and without the noise. 

Second, if \(r_j=1\), the error \(E_j\) must anticommute with \(\sigma^\alpha\), because for \(E_j=\sigma^\alpha\), the element \(\pm \sigma^\alpha\otimes I_{\bar{\mathcal{A}}_j}\) lie in \(\mathcal{S}\) and from the definition of the stabilizer group all element of \(\mathcal{S}\) commutes with each other so \(\mathcal{S}\) can not contain an element \(Q_j\otimes_{k\neq j}\sigma^k\) with \(Q_j\in\{X_j,Y_j,Z_j\}\) and \(Q_j\neq \sigma^\alpha\), therefore the error \(E_j\) commutes with whole group \(\mathcal{S}\), leaving the state unchanged as in Case~\ref{case:1a} so that Step~\ref{protocol:detection} detect no noise. Thus, the capacity of qubit \(j\) drops from \(2\) to \(2|1-2p|\) while the capacities of all other qubits stay the same. The noisy qubit is then located, and the protocol stops here. For example, the state of \(N\) qubit system \(|0\rangle^{\otimes N}\). For this state every single qubit stabilizer group \( \mathcal{S}_{\mathcal{A}_i}=\{I,Z_i\}\). So a bit flip \(X_j\) lowers the capacity of qubit \(j\) alone.

The capacity of the noisy qubit does not change when the following condition holds:
\begin{itemize}
    \item[(\(C1'\))]  Every element of the single-qubit stabilizer group \(\mathcal{S}_{\{j\}}\) commutes with \(E_j\).
\end{itemize}

Thus, when \((C1')\) holds, the error is hidden from every single qubit, although Step \ref{protocol:detection} shows that error is present, and we have to go to Step \ref{protocol:i_rest}.

{\it Step \ref{protocol:i_rest}. \textbf{Compute CEG, \(\Delta_{i|\mathrm{rest}}.\)}}
We start with the bipartition \(j|\text{rest}\), in which the noisy qubit \(j\) is separated from all the other qubits. Its gap is given by Eq.~(\ref{eq:i_rest_gap}) with \(\mathcal{A}_1 =\{j\}\) and \(\bar{\mathcal{A}}_1=\text{rest}\), and without noise it is \(r-r_j-r_{\bar{j}}\) by Eq.~(\ref{eq:k-localErgG}). In Case~\ref{case:1b}, the first term of Eq.~\eqref{eq:i_rest_gap} is \(F_{G}(\tilde{\rho}_N^{\mathcal{S}})=r-1+q\) and the second term remains \(r_j\), because the capacity of qubit \(j\) has not changed, and the third term remains \(r_{\bar{j}}\), because no error acts on the rest. Therefore, we obtain
\begin{eqnarray}
\Delta_{j|\mathrm{rest}}(\tilde{\rho}_N^{\mathcal{S}})&=&r-1+q-r_j-r_{\bar{j}}=\Delta_{j|\mathrm{rest}}(\rho_N^{\mathcal{S}})-(1-q).
    \label{eq:j_rest_single_error}
\end{eqnarray}
Thus, the gap of the noisy qubit decreases by \(1-q\).

It remains to see what happens to a qubit \(i\neq j\), on which no error acts. For \(i|\mathrm{rest}\) with \(\mathcal{A}_1=\{i\}\), the second term remains \(r_i\), but the rest \(\bar{\mathcal{A}_1}\) now contains the noisy qubit \(j\). As in Sec.~\ref{subsec:CEG2noise}, tracing out qubit \(i\) leaves only the element of the form \(I_{\mathcal{A}_1}\otimes g_{\bar{\mathcal{A}}_1}\), and the operators \(g_{\bar{\mathcal{A}}_1}\) form the stabilizer group \(\mathcal{S}_{\bar{\mathcal{A}}_1}\) of the rest, whose rank is \(r_{\bar{i}}\). If all the elements of \(\mathcal{S}_{\bar{\mathcal{A}}_1}\) commute with \(E_j\), the third term remains \(r_{\bar{i}}\), and the gap of \(i|\mathrm{rest}\) also decrease by \(1-q\). The gaps alone then tell which of the two qubits is noisy. This does not happen when the following condition holds:

\begin{itemize}
 \item[(\(C2'\))] For every qubit $i\neq j$ the stabilizer group $\mathcal{S}_{\bar{\mathcal{A}}_1}$ of the rest, with \(\mathcal{A}_1=\{i\}\), contains an element that anti-commutes with \(E_j\).
\end{itemize}

If \((C2')\) holds, the state of the rest belongs to Case~\ref{case:1b}, and \(F_{\bar{\mathcal{A}}_1}(\tilde{\rho}_{\bar{\mathcal{A}}_1})=r_{\bar{i}}-1+q\). Therefore, Eq.~\eqref{eq:i_rest_gap}, we obtain 
\begin{eqnarray}
\Delta_{i|\mathrm{rest}}(\tilde{\rho}_N^{\mathcal{S}})&=&r-1+q-r_i-(r_{\bar{i}}-1+q)=\Delta_{j|\mathrm{rest}}(\rho_N^{\mathcal{S}}).
    \label{eq:i_rest_single_error}
\end{eqnarray}
Thus, the gap \(i|\mathrm{rest}\) does not change. Using these conditions, we obtain the following theorem.
\begin{theorem} 
Let a Pauli error \(E_j\in\{X_j,Y_j,Z_j\}\) with probability \(0< p<1\) act on an unknown qubit $j$ of the stabilizer code state $\rho^{\mathcal{S}}_{_N}$ such that \(\mathcal{S}_-\) is non-empty (Case~\ref{case:1b}), then  the three steps of the protocol give the following.
\begin{itemize}
    \item[(i)] Step \ref{protocol:detection}: The GCEC decreases from \(2r\) to \(2r-4p\) for \(p\leq \frac{1}{2}\), and \(2r\) to \(2r-4(1-p)\) for \(p>\frac{1}{2}\), so the noise is detected. 

    \item [(ii)] Step \ref{protocol:single_check}: If the capacity of the qubit \(j\) changes if \((C1')\) does not hold, and  the capacity of other every qubit is unchanged. 

    \item [(iii)] Step \ref{protocol:i_rest}: If \(C1'\) hold, the gap of \(j|\text{rest}\) decreases by \(2p\) for \(p\le\frac{1}{2}\) [ by \(2(1-p)\) for \(p>\frac{1}{2}\)]. For \(i\neq j\), the gap of \(i|\text{rest}\) is unchanged if \(C2'\) holds for this \(i\).  
    \end{itemize}

\end{theorem} 
\begin{proof}
\((i)\) In Case~\ref{case:1b}, the GCEC decreases by \(2(1-q)\) using Eq.~(\ref{eq:gcec_decrease_two_error}), where \(1-q=2p\) for \(p\le\frac{1}{2}\) and \(2(1-p)\) for \(p>\frac{1}{2}\). \((ii)\) No error acts on the qubits \(i\neq j\), so their capacities do not change. As shown in Step \ref{protocol:single_check}, the capacity of qubit \(j\) changes only for \(r_j=1\), i.e., when \((C1'\) does not hold. \((iii)\) If \(C1'\) holds, the gap \(j|\text{rest}\) decreases by \(1-q\)as Eq.~(\ref{eq:i_rest_sim}).  If \(C2'\) holds for \(i\neq j\), the gap of \(i|\text{rest}\) is unchanged from Point ~\ref{pt:third}.
\end{proof}

\textbf{Example: Three-qubit GHZ state.} The stabilizer group of the state $|\text{GHZ}_3\rangle=\frac{1}{\sqrt{2}}(|000\rangle+|111\rangle)$, is
$\mathcal{S}=\langle X_1X_2X_3,\,Z_1Z_2,\,Z_2Z_3\rangle$ with rank $r=3$ \cite{Toth2005}. The state contains \(2^r=8\) elements and can be rewritten as
\begin{eqnarray}
    \rho^S_{_3}&=&\frac{1}{8}\big[\,I+Z_1Z_2+Z_1Z_3+Z_2Z_3\nonumber\\
    &+&X_1X_2X_3-X_1Y_2Y_3
    -Y_1X_2Y_3-Y_1Y_2X_3\,\big].
\end{eqnarray}
Let the error be \(E_1=X_1\), act on the first qubit, \(j=1\). Depending on the commutation relations of the elements with the error, the two sets are given by 
\begin{eqnarray}
 \mathcal{S}_-=\big\{I,\,Z_2Z_3,\,X_1X_2X_3,\,-X_1Y_2Y_3\big\},\nonumber\\
    \mathcal{S}_-=\big\{Z_1Z_2,\,Z_1Z_3,\,-Y_1X_2Y_3,\,-Y_1Y_2X_3\big\}.
    \label{eq:com_anti_com_set_single}
\end{eqnarray}
The set \(\mathcal{S}_-\) is non-empty, so the error belongs to Case~\ref{case:1b}. The corresponding noisy state reads as
\begin{eqnarray}
    \bar{\rho}^S_{_3}&=&\frac{1}{8}\big[\,I+Z_2Z_3+X_1X_2X_3-X_1Y_2Y_3\nonumber\\
    &&+(1-2p)\big(Z_1Z_2+Z_1Z_3\nonumber\\
    &&-Y_1X_2Y_3-Y_1Y_2X_3\big)\big].
\end{eqnarray}
{\it Step~\ref{protocol:detection}.} The global term changes from $F_G(\rho^S_{_3},H)=3$ to
$F_G(\bar{\rho}^S_{_3},H)=3-2p$ for $0\le p\le\frac{1}{2}$. The GCEC thus decreases from \(6\) to \(6-4p\), indicating a noisy state.

{\it Step~\ref{protocol:single_check}.} The reduced state for each local qubit as $\rho_{\{i\}}=\frac{1}{2}I_2$, both before and after the noise. Therefore, the capacity of every qubit is zero in both cases. Hence, \((C1')\) holds and we go to Step \ref{protocol:i_rest}.

{\it Step~\ref{protocol:i_rest}.} Since the single-qubit states are maximally mixed, $F_{\mathcal{A}_1}=0$ in every bipartition.  The reduced states of the rest partition are given by
\begin{eqnarray}
    \bar{\rho}_{23}=\tfrac{1}{4}\big[~I + Z_2Z_3~\big],\quad
    \bar{\rho}_{13}=\tfrac{1}{4}\big[I+(1-2p)~Z_1Z_3\big],\quad
    \bar{\rho}_{12}=\tfrac{1}{4}\big[I+(1-2p)~Z_1Z_2\big].
\end{eqnarray}
Here $\bar{\rho}_{23}=\rho_{23}$. The elements \(Z_1Z_3\) and \(Z_1Z_2\) anticommute with \(X_1\), so \((C2')\) holds as well. Using $\Delta=F_G-F_{\mathcal{A}_1}-F_{\mathcal{A}_2}$, the noiseless gap is $3-0-1=2$ for every bipartition, and
after the noise, we obtain the gaps as shown in Table~\ref{tab:ghz3}.
\begin{table}[h]
    \centering
    \begin{tabular}{|c|c|c|c|c|}
        \hline
        $\mathcal{A}_1|\mathcal{A}_2$ & $F_{\mathcal{A}_1}$ & $F_{\mathcal{A}_2}$ & $\Delta$ before & $\Delta$ after \\
        \hline
        $1|23$ & $0$ & $1$      & $2$ & $2-2p$ \\
        $2|13$ & $0$ & $1-2p$   & $2$ & $2$ \\
        $3|12$ & $0$ & $1-2p$   & $2$ & $2$ \\
        \hline
    \end{tabular}
    \caption{Gaps of the three bipartitions $i|\mathrm{rest}$ of the three-qubit GHZ state before and after a bit flip on the
    first qubit, for $0\le p\le\frac{1}{2}$ ($F_G=3-2p$). For $\frac{1}{2}<p\le1$, $2p$ is replaced by $2-2p$.}
    \label{tab:ghz3}
\end{table}
Only the gap of the bipartition $1|23$ changes, so we conclude that the first qubit is affected by noise.

\section{Relation between Clifford ergotropy and entanglement for pure states}

Any two-qubit pure state can be written as 
\begin{eqnarray}
    \ket{\psi}=U_{\mathcal{A}_1}\otimes U_{\mathcal{A}_2}(\cos \theta \ket{00}+\sin\theta\ket{11}) =U_{\mathcal{A}_1}\otimes U_{\mathcal{A}_2} |\psi_{\theta}\rangle 
\end{eqnarray}
where \(U_{\mathcal{A}_1}\) and \(U_{\mathcal{A}_2}\) are the general local unitary operators acting on both subsystems. The concurrence of this state is given by \(C(\ket{\psi})=\sin 2\theta\) \cite{Su2021}. For the state \( \ket{\psi}_{\theta}\), the correlation matrix takes the form as  
\begin{eqnarray}
    T_D=\begin{pmatrix}
        \sin 2\theta & 0 &0\\
        0 & -\sin 2\theta & 0\\
        0 & 0 & 1
    \end{pmatrix}
\end{eqnarray}
Therefore, the \(T\) matrix corresponding the state \(\ket{\psi}\) is \(T=R_{\mathcal{A}_1}T R_{\mathcal{A}_2}^T\) where \(R_{\mathcal{A}_1}\) and \(R_{\mathcal{A}_2}\) represents the orthogonal matrix of each subsystem, respectively \cite{Su2021}. So, the element of the \(T\) can be written as
\begin{eqnarray}
    T_{ij} &=& \sum_{m,n} (R_{\mathcal{A}_1})_{im} (T_D)_{mn}(R_{\mathcal{A}_2}^T)_{nj}\nonumber\\
    &=& \sum_m (R_{\mathcal{A}_1})_{im} (T_D)_{mm}(R_{\mathcal{A}_2}^T)_{mj}\nonumber\\
    &=&\sin 2\theta (R_{\mathcal{A}_1})_{i1} (R_{\mathcal{A}_2})_{j1} - \sin 2\theta (R_{\mathcal{A}_1})_{i2} (R_{\mathcal{A}_2})_{j2} \nonumber\\ &&~~~~~~~~~~~~~~~~+ (R_{\mathcal{A}_1})_{i3} (R_{\mathcal{A}_2})_{j3} \nonumber\\
    &=& \sin 2\theta \big[(R_{\mathcal{A}_1})_{i1} (R_{\mathcal{A}_2})_{j1} -(R_{\mathcal{A}_1})_{i2} (R_{\mathcal{A}_2})_{j2} \nonumber\\ &+& (R_{\mathcal{A}_1})_{i3} (R_{\mathcal{A}_2})_{j3}\big] + (1-\sin2\theta)(R_{\mathcal{A}_1})_{i3} (R_{\mathcal{A}_2})_{j3}\nonumber\\
\end{eqnarray}
Using the Cauchy–Schwarz inequality, we can write as
\begin{eqnarray}
    |T_{ij}| &\leq& \sin 2\theta  \big|(R_{\mathcal{A}_1})_{i1} (R_{\mathcal{A}_2})_{j1} -(R_{\mathcal{A}_1})_{i2} (R_{\mathcal{A}_2})_{j2} \nonumber\\ &+& (R_{\mathcal{A}_1})_{i3} (R_{\mathcal{A}_2})_{j3}\big| + (1-\sin 2\theta)|(R_{\mathcal{A}_1})_{i3} (R_{\mathcal{A}_2})_{j3}|\nonumber\\
    \label{eq:cauchy}
\end{eqnarray}
The first term of the Eq.~(\ref{eq:cauchy}) can be upper bounded as
\begin{eqnarray}
   &&\big|(R_{\mathcal{A}_1})_{i1} (R_{\mathcal{A}_2})_{j1} -(R_{\mathcal{A}_1})_{i2} (R_{\mathcal{A}_2})_{j2}  + (R_{\mathcal{A}_1})_{i3} (R_{\mathcal{A}_2})_{j3}\big| \nonumber\\&\leq&  \sqrt{{(R_{\mathcal{A}_1})_{i1}}^2 +{(R_{\mathcal{A}_1})_{i2}}^2 + {(R_{\mathcal{A}_1})_{i3}}^2}\nonumber\\&&~~~~~~~~~~~~\sqrt{{(R_{\mathcal{A}_2})_{i1}}^2 +{(R_{\mathcal{A}_2})_{i2}}^2 + {(R_{\mathcal{A}_2})_{i3}}^2}\nonumber\\
   &\leq& 1,
   \label{eq:orthogonal_vec}
\end{eqnarray}
where we use the fact that any row or column vector of any orthogonal matrix is orthonormalized. Therefore, using Eq.~(\ref{eq:orthogonal_vec}), we can write Eq.~(\ref{eq:cauchy}) as
\begin{eqnarray}
    |T_{ij}| \leq \sin 2 \theta +(1-\sin 2 \theta) |(R_{\mathcal{A}_1})_{i3} (R_{\mathcal{A}_2})_{j3}|
    \label{eq:ineq}
\end{eqnarray}
To  calculate \(F_{CC}\),  we obtain (using Eq.~(\ref{eq:ineq}))
\begin{eqnarray}
    |T_{ij}| +|T_{kl}| &\leq& 2 \sin 2 \theta\nonumber \\&+& (1-\sin 2\theta)(|(R_{\mathcal{A}_1})_{i3} (R_{\mathcal{A}_2})_{j3}| \nonumber\\ &+& |(R_{\mathcal{A}_1})_{k3} (R_{\mathcal{A}_2})_{l3}|)\nonumber\\
    &&\text{with}~~\qquad i\neq k~\text{and}~j\neq l.
    \label{eq:element}
\end{eqnarray}
The upper bound of the second term of Eq.~(\ref{eq:element}) can be written as
\begin{eqnarray}
    &&|(R_{\mathcal{A}_1})_{i3} (R_{\mathcal{A}_2})_{j3}| + |(R_{\mathcal{A}_1})_{k3} (R_{\mathcal{A}_2})_{l3}|\nonumber\\
    &\leq& \sqrt{{(R_{\mathcal{A}_1})_{i3}}^2 + {(R_{\mathcal{A}_1})_{k3}}^2 } \sqrt{{(R_{\mathcal{A}_2})_{j3}}^2 + {(R_{\mathcal{A}_2})_{l3}}^2}\nonumber\\
   & \leq& 1.
\end{eqnarray}
Therefore, for \(i\neq k\) and \(j\neq l\), we have
\begin{eqnarray}
    |T_{ij}| + |T_{kl}| \leq \sin 2 \theta +1.
\end{eqnarray}
Thus for the class of pure two-qubit states for which \(F_G(\ket{\psi})=F_{CC}\),  the global ergotropic capacity can be upper bounded as \(C_{\mathcal{C}}^G(\rho_{_2},H)\leq 2(C(\ket{\psi})+1)\). Similarly, the eqgotropic gap can be upper bounded by \(\Delta_{\mathcal{C}}^2(\rho_{_2},H)\leq C(\ket{\psi})+1-A-B\).

\end{document}